\documentclass[prapplied, reprint, superscriptaddress, floatfix, longbibliography]{revtex4-2}

\usepackage{mathtools}
\usepackage{textgreek}
\usepackage{graphicx}
\usepackage{bm}
\usepackage{hyperref}
\usepackage{braket}
\usepackage{xcolor}
\usepackage{multirow}
\usepackage{placeins}
\usepackage{mleftright}
\usepackage[norefs, nocites, ignoreunlbld]{refcheck}
\usepackage{makecell}

\begin{document}

\title{Blind generation of frequency-tunable shaped microwave photons through qubit-based calibration}
\author{Zhiling~Wang}
\email{zhiling.wang@riken.jp}

\affiliation{RIKEN Center for Quantum Computing (RQC), Wako, Saitama 351-0198, Japan}

\author{Takeaki~Miyamura}
\affiliation{Department of Applied Physics, Graduate School of Engineering, The University of Tokyo, Bunkyo-ku, Tokyo 113-8656, Japan}
\author{Kotaro~Uchida}
\affiliation{Department of Applied Physics, Graduate School of Engineering, The University of Tokyo, Bunkyo-ku, Tokyo 113-8656, Japan}

\author{Hiroto~Mukai}
\affiliation{Department of Applied Physics, Graduate School of Engineering, The University of Tokyo, Bunkyo-ku, Tokyo 113-8656, Japan}
\author{Kohei~Matsuura}
\affiliation{Department of Applied Physics, Graduate School of Engineering, The University of Tokyo, Bunkyo-ku, Tokyo 113-8656, Japan}

\author{Yasunobu~Nakamura}

\affiliation{RIKEN Center for Quantum Computing (RQC), Wako, Saitama 351-0198, Japan}
\affiliation{Department of Applied Physics, Graduate School of Engineering, The University of Tokyo, Bunkyo-ku, Tokyo 113-8656, Japan}

\date{\today}

\begin{abstract}
Quantum communication between discrete quantum modules is a promising approach toward scalable quantum computing. For superconducting quantum systems, itinerant microwave photons provide a natural medium for quantum communication, and controlling temporal envelopes and frequencies of such photons is essential for realizing high-fidelity quantum interfaces. Here, we demonstrate a photon shaping protocol that generates frequency-tunable microwave photons with programmable temporal modes via calibration based on measurements performed solely on a fixed-frequency emitter qubit. By combining qubit decay and Ramsey measurements, we extract the information needed to characterize the photon envelope and instantaneous frequency, establishing a mapping between them and the applied drive parameters. This emitter-only protocol enables us to estimate the temporal envelope and instantaneous frequency of the emitted photon and to recalibrate its generation without directly measuring the propagating field, an approach we term blind photon shaping. We experimentally generate photons over a tunable frequency range of $60$~MHz with controllable temporal modes, achieving an average mode overlap of $97.5\%$ across the tested frequencies and temporal modes. Our approach provides a hardware-efficient strategy for microwave photon shaping and offers a practical route toward scalable modular superconducting quantum networks.
\end{abstract}

\maketitle
\section{Introduction\label{sec:introduction}}

In recent years, superconducting quantum circuits have emerged as one of the most promising platforms for realizing practical quantum computation~\cite{google2025quantum, lacroix_scaling_2025}. Significant progress has been achieved in qubit coherence, gate fidelity, and error correction, enabling processors containing hundreds of qubits~\cite{google2025quantum,lacroix_scaling_2025,campbell2024series}. Nevertheless, further scaling toward fault-tolerant quantum computing remains challenging. Integrating an increasingly large number of qubits onto a single chip faces several practical limitations, including qubit frequency allocation~\cite{hertzberg_laser-annealing_2021}, limited cryogenic cooling power~\cite{raicu_cryogenic_2025}, and the high density of control and readout lines~\cite{krinner_engineering_2019}. Consequently, distributed quantum computing, in which multiple smaller quantum processors are interconnected through quantum communication channels, has become an attractive route toward large-scale superconducting quantum computing~\cite{cirac_quantum_1997, webber_impact_2022, bravyi_future_2022, ang_arquin_2024, caleffi_distributed_2024, mohseni_how_2025,croot2025enabling,higgott2026low}.

Microwave-based interconnections between separated superconducting qubit processors have been demonstrated in two approaches. One approach uses discrete standing-wave modes of the transmission line to mediate interactions between remote processors~\cite{zhong2019violating,leung2019deterministic,chang2020remote,zhong2021deterministic,burkhart2021error,niu2023low,mollenhauer_high-efficiency_2024,sundaresan2026meter,qiu2025deterministic}. Alternatively, quantum information can be transferred through propagating microwave photons, which serve as flying qubits on transmission lines. A series of experiments has successfully demonstrated high-fidelity state transfer and remote-entanglement generation through the emission and capture of propagating microwave photons~\cite{kurpiers2018deterministic,axline2018demand,campagne2018deterministic,kurpiers2019quantum,storz2023loophole,qiu2025deterministic,storz2025complete,kulikov2026arbitraryphaseczgateremote,kulikov2026experimental,miyamura2026deterministic,sunada2026temporal,hernandez2026emission}. In this approach, the emitted photon must satisfy two essential requirements to realize efficient communication. First, the carrier frequency must be well matched to the receiving interface. Second, its temporal shape must be properly controlled to satisfy the time-reversal condition required for efficient capture~\cite{cirac_quantum_1997}. Beyond quantum communication, precise control over both the temporal envelope and the instantaneous frequency also provides important building blocks for temporal-mode and frequency-bin encoding, which offer additional degrees of freedom for quantum information processing and error-detectable communication protocols~\cite{sunada2026temporal,wang2026generation,yang2025deterministic,hernandez2026emission,o2025deterministic}.

Although temporal shaping of microwave photons has been demonstrated, achieving precise and flexible control of the photon frequency at the same time remains challenging. One approach relies on direct characterization of the emitted field. Such characterization typically requires additional components such as circulators, increasing experimental complexity and loss~\cite{kurpiers2018deterministic,axline2018demand,kurpiers2019quantum,campagne2018deterministic,sunada2026temporal,miyamura2026deterministic}. More recent studies have demonstrated deterministic quantum communication without direct photon characterization~\cite{qiu2025deterministic,storz2023loophole,storz2025complete,kulikov2026arbitraryphaseczgateremote,kulikov2026experimental,hernandez2026emission}. In these schemes, however, the emitted-photon frequency is largely determined by the resonance frequency of the interface, limiting the flexibility in selecting the photon frequency. Moreover, temporal phase distortions of the emitted photon are not independently diagnosed at the emitting node, potentially reducing photon-absorption efficiency at the detection node. Although tunable qubits or resonators can extend the accessible frequency range~\cite{peng2016tuneable, zhou2020tunable, kurpiers2018deterministic, kannan2023demand,qiu2025deterministic, li2023frequency}, they require more sophisticated device designs and additional control resources~\cite{krantz2019quantum}. Theoretical protocols have also been proposed for generating shaped photons at frequencies away from the emitter–interface resonance~\cite{penas2023improving,pernas2026shaping}. These analyses do not explicitly account for a Purcell filter, in particular for the case in which the resonator and filter modes both contribute to the photon emission~\cite{miyamura2026deterministic}. These limitations motivate an approach that can apply to experimental details beyond an idealized situation, enabling programmable temporal shaping and flexible frequency control without directly characterizing the propagating field.

In this work, we experimentally demonstrate a frequency-tunable photon-shaping protocol on a superconducting quantum circuit without directly characterizing the propagating field, which we call blind photon shaping. By combining decay measurements and Ramsey-type measurements performed solely on the emitter, we establish the mapping between the drive parameters and the emitted-photon parameters. This mapping enables the controllable generation of microwave photons with programmable temporal envelopes and tunable frequencies, while an emitter-based correction procedure further improves their agreement with the target modes.  Independent direct measurements of the emitted field are used only to validate the protocol, confirming the predicted carrier frequencies and temporal modes.

\section{Theory of blind shaping\label{sec:theory}}

\begin{figure}
    \centering
    \includegraphics{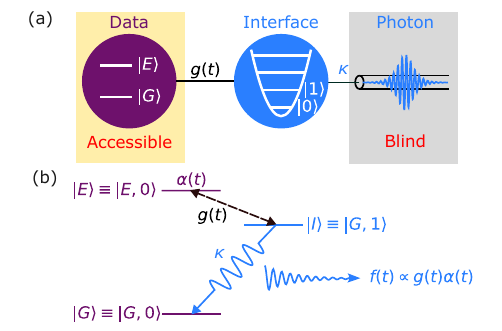}
    \caption{Protocol for blind photon shaping.~(a)~Schematic of a superconducting quantum communication interface. A data qubit is coupled to an interface mode through a controllable interaction $g(t)$, while the interface couples to a transmission line with decay rate $\kappa$. In the blind-shaping protocol, only the data qubit is measured, whereas the emitted propagating photon remains unmeasured. (b)~Equivalent hardware-independent three-state model in the single-excitation manifold. The controllable coupling $g(t)$ transfers the excitation from the emitter state $\ket{E}$ to the intermediate state $\ket{I}$, which emits into the propagating mode $f(t)$ through a unidirectional decay channel with rate $\kappa$, leaving the system in the ground state $\ket{G}$. For the physical system in (a), these states correspond to $\ket{E}\equiv\ket{E,0}$, $\ket{G}\equiv\ket{G,0}$, and $\ket{I}\equiv\ket{G,1}$, where the first and second entries denote the qubit and resonator states, respectively.
    }
    \label{fig:scheme}
\end{figure}

A common architecture for superconducting quantum communication is illustrated in Fig.~\ref{fig:scheme}(a). A data qubit is coupled to an interface mode through a controllable interaction strength $g(t)$, while the interface is coupled to a transmission line with decay rate $\kappa$. By engineering the interaction $g(t)$, quantum information can be coherently transferred between the stationary qubit and an itinerant microwave photon, while simultaneously controlling the emitted-photon mode~\cite{srinivasan2014time,pechal2014microwave}.

Restricting the dynamics to the single-excitation manifold, this system can be represented by a general three-state model shown in Fig.~\ref{fig:scheme}(b). Here, $\ket{E}$ denotes the emitter state carrying the excitation, $\ket{I}$ is the intermediate interface state coupled to the transmission line, and $\ket{G}$ is the ground state after the photon emission. For the qubit–resonator system in Fig.~\ref{fig:scheme}(a), these states correspond to $\ket{E}\equiv\ket{E,0}$, $\ket{G}\equiv\ket{G,0}$, and $\ket{I}\equiv\ket{G,1}$, respectively, where the two entries denote the qubit and resonator states. In the rotating frame at the frequency of $\ket{I}$,~$\omega_{I}$, the system can be described with a coherent interaction between $\ket{E}$ and $\ket{I}$ by the effective Hamiltonian~\cite{pernas2026shaping}
\begin{equation}
\hat{H}_{\text{eff}}/\hbar=g^*(t)\ket{E}\bra{I}+g(t)\ket{I}\bra{E},
\label{eq:Hamil-eff}
\end{equation}
and the interface state $\ket{I}$ is coupled to the propagating mode through a radiative channel with an effective decay rate $\kappa$. Within the single-excitation manifold, the state of the system can be expressed as
\begin{equation} 
\ket{\Psi} = \alpha(t)\ket{E} + \beta(t)\ket{I} + \ket{G}\otimes\ket{\psi(t)}.\label{eq:single-ex-wf} 
\end{equation}
Here $\alpha(t)$~($\beta(t)$) represents the complex probability amplitude of the occupation in the emitter (intermediate) state, and $\ket{\psi(t)}$ is the wave function of the emitted-photon state with a temporal-mode function $f(t)$,
\begin{equation}
    \ket{\psi(t)}=\int_0^t f(\tau)\hat{a}_\tau^\dagger d\tau\ket{0}.
    \label{eq:propa-wf}
\end{equation}
Here, $\ket{0}$ is the vacuum state of the propagating modes in the transmission line, and $\hat{a}_{\tau}^\dagger$ is the creation operator of an instantaneous temporal mode at time $\tau$. 

Combining the coherent interaction in Eq.~\eqref{eq:Hamil-eff} with the standard input--output description of the radiative decay channel yields 
\begin{equation} 
\begin{split} 
\dot{\alpha}(t) &= -ig^*(t)\beta(t),\\ 
\dot{\beta}(t) &= -ig(t)\alpha(t) -\frac{\kappa}{2}\beta(t),\\
f(t) &= \sqrt{\kappa}\,\beta(t).
\end{split} 
\label{eq:time-evolution} 
\end{equation}
In the fast-decay limit $\kappa\gg g_{\mathrm{eff}}$, the intermediate state can be adiabatically eliminated~\cite{miyamura2025generation}, resulting in $\dot{\beta}(t)\approx 0$ and $|\beta(t)|^2\approx 0$. Therefore, for the output mode $f(t)$, we obtain the following two relations:
\begin{eqnarray}
    |\alpha(t)|^2&\approx&1-\int_0^t|f(\tau)|^2d\tau,\label{eq:conservation}\\
    f(t)&\approx&\frac{-2i}{\sqrt{\kappa}}g(t)\alpha(t).\label{eq:phase-wf}
\end{eqnarray}
Equation~\eqref{eq:conservation} expresses the conservation of excitation probability within the single-excitation manifold. Thus, we can define a decay rate of the excitation in the emitter, $\Gamma(t)$, based on the following equation~\cite{miyamura2025generation,mcintyre2025protocols},
\begin{equation}
    \Gamma(t)=-\frac{1}{|\alpha(t)|^2}\frac{d|\alpha(t)|^2}{dt}=\frac{|f(t)|^2}{1-\int_0^t|f(\tau)|^2d\tau}.
    \label{eq:decay-rate}
\end{equation}
This equation builds a relation between the emitter's decay rate and the envelope of the emitted photon, $|f(t)|$. Thus, for a target envelope $|f(t)|$, the emitter decay rate $\Gamma(t)$ should be controlled as in Eq.~\eqref{eq:decay-rate}.

Equation~\eqref{eq:phase-wf} further shows that the emitted photon mode is determined by the product of the coupling $g(t)$ and the complex probability amplitude of the emitter state, $\alpha(t)$. Taking the time derivative of the phase gives the instantaneous photon frequency in the rotating frame,
\begin{equation}
    \omega_{\text{ph,rot}}(t)=\frac{d}{dt}\arg(g(t))+\frac{d}{dt}\arg(\alpha(t)).
    \label{eq:freq-relation-eff}
\end{equation}
Here, $g(t)$ is externally controlled during the photon-emission process, and therefore its phase is known a priori. The remaining contribution can be obtained from measurements of the phase of the complex probability amplitude $\alpha(t)$. 

Equations~\eqref{eq:decay-rate} and~\eqref{eq:freq-relation-eff} show that the complex probability amplitude $\alpha(t)$, together with the known effective coupling $g(t)$, provides all the information required for blind photon shaping. Specifically, these quantities allow us to determine both the effective decay rate $\Gamma(t)$ and the emitted photon frequency $\omega_{\mathrm{ph}}(t)$. Consequently, measuring the complex probability amplitude of the qubit state is sufficient to control the temporal envelope and instantaneous frequency of the emitted photon~\cite{miyamura2025generation}. This establishes the basis for the blind-shaping protocol, allowing photon generation and optimization without direct measurements of the emitted field.

\section{Experiment}

\subsection{Device}
We implement the scheme introduced above using a device with the same structure as the one used in Ref.~\citenum{miyamura2026deterministic}. The device consists of a single fixed-frequency transmon qubit and two resonator--filter systems. In our experiment, we only use one of these resonator--filter systems. In the experiment, we use the first three energy levels $\{\ket{g},\ket{e},\ket{f}\}$ of the transmon to demonstrate the Raman transition for the photon emission, with transition frequencies $\omega_{ge}/2\pi=7981$~MHz and $\omega_{ef}/2\pi=7625$~MHz.

The coupling in the resonator--filter system and the external coupling for the filter are designed so that two hybridized modes are partially overlapping, allowing us to achieve a broad bandwidth of more than $100$~MHz in the photon emission port~\cite{miyamura2026deterministic}. Other device parameters can be found in Appendix~\ref{app_sec:setup}.

\subsection{Characterization of the relation between the drive condition and emitted photon shape\label{sub-sec:2-2-chara}}

\begin{figure*}
    \centering
    \includegraphics{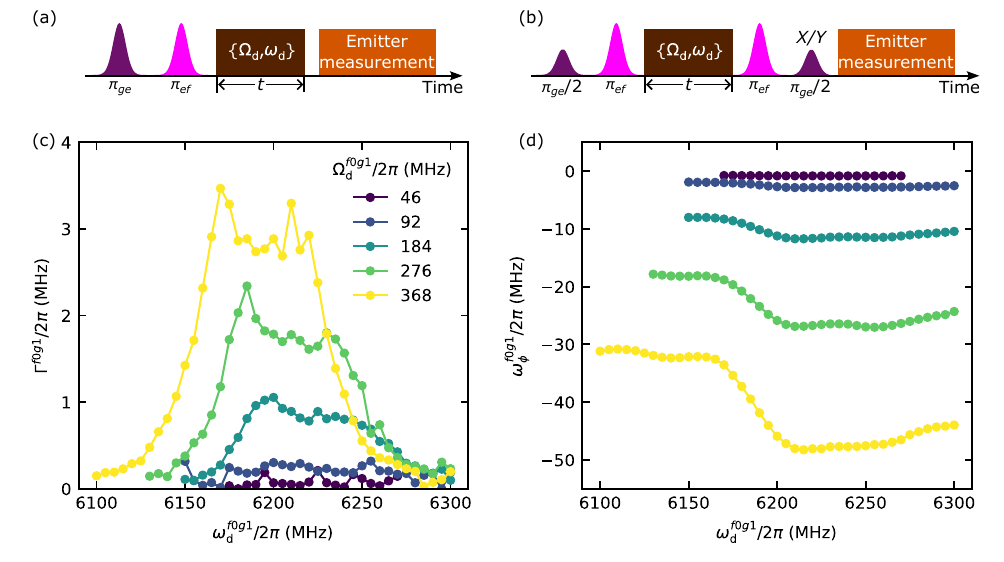}
    \caption{Decay and Ramsey measurement using the $\ket{f0}$--$\ket{g1}$ transition.
    (a)~Pulse sequence for extracting the emitter decay rate, $\Gamma^{f0g1}$. For the $\ket{f0}$--$\ket{g1}$ transition, the $\ket{E}$ state is prepared by sequential $\pi_{ge}$ and $\pi_{ef}$ pulses. The population decay rate of the $|E\rangle$ state is measured as a function of the drive condition $\{\Omega_{\text{d}}^{f0g1},\omega_{\text{d}}^{f0g1}\}$. (b)~Ramsey-type sequence for extracting the phase evolution of the complex probability amplitude $\alpha(t)$ under the Raman drive. The first $\pi/2$ rotation between $\ket{G}$ and $\ket{E}$ is implemented by a $\pi_{ge}/2$ pulse followed by a $\pi_{ef}$ pulse for the $\ket{f0}$--$\ket{g1}$ transition, and the second one is applied in reverse order.
    (c)~Measured decay rate $\Gamma^{f0g1}$ under different $\ket{f0}$--$\ket{g1}$ drive conditions.
    (d)~Measured phase frequency $\omega_{\phi}^{f0g1}$ under different $\ket{f0}$--$\ket{g1}$ drive conditions. The colors in (c), corresponding to different drive powers, are used consistently in (d).}
    \label{fig:cali-results}
\end{figure*}

A general photon shaping requires the map between the experimentally controlled drive parameters, namely the drive amplitude $\Omega_{\text{d}}$ and drive frequency $\omega_{\text{d}}$, and the emitted-photon parameters $\Gamma$ and $\omega_{\text{ph}}$. In our experiment, the effective coupling $g(t)$ is realized through Raman transitions via microwave drives. More generally, the same effective coupling can be implemented using a tunable coupler~\cite{o2025deterministic,yang2025deterministic}, making the protocol applicable to different hardware architectures. We characterize this mapping for two Raman processes, the $\ket{f0}$--$\ket{g1}$ and $\ket{e0}$--$\ket{g1}$ transitions. In the following text, we show the results from the $\ket{f0}$--$\ket{g1}$ transition, while the results from the $\ket{e0}$--$\ket{g1}$ transition can be found in Appendix~\ref{app:e0_g1_results}.
 
We first characterize the emitter decay rate using the sequence shown in Fig.~\ref{fig:cali-results}(a). The qubit is initialized in the emitter excitation state $\ket{E}$, corresponding to $\ket{f}$ for the $\ket{f0}$--$\ket{g1}$ transition. A Raman drive with constant amplitude $\Omega_{\text{d}}^{f0g1}$ and frequency $\omega_{\text{d}}^{f0g1}$ is then applied for a variable duration. Finally, the population of the emitter excitation state $\ket{f}$ is measured. Fitting the measured population to an exponential decay yields the effective decay rate $\Gamma^{f0g1}$ for the corresponding drive condition $\{\Omega_{\text{d}}^{f0g1},\omega_{\text{d}}^{f0g1}\}$. The extracted values are shown in Fig.~\ref{fig:cali-results}(c). The non-Lorentzian lineshape of $\Gamma^{f0g1}(\omega_{\text{d}}^{f0g1})$ comes from the design of the resonator--filter system~\cite{miyamura2026deterministic}. Details on calibrating the drive strength can be found in Appendix~\ref{app:stark_shift}. 

To determine the phase of the complex probability amplitude, $\arg(\alpha(t))$, we use the Ramsey-type sequence shown in Fig.~\ref{fig:cali-results}(b). The qubit is initialized in the superposition state of the emitter, $(\ket{G}+\ket{E})/\sqrt{2}$, corresponding to $(\ket{g}+\ket{f})/\sqrt{2}$ in this case. Then, after a Raman drive with constant $\{\Omega_{\text{d}}^{f0g1},\omega_{\text{d}}^{f0g1}\}$, a final $\pi/2$ rotation along the effective $X$- or $Y$-axis between $\ket{G}$ and $\ket{E}$ is applied, allowing the phase of the complex probability amplitude $\alpha(t)$ from the $\ket{f0}$--$\ket{g1}$ transition, $\alpha^{f0g1}(t)$, to be extracted. Details can be found in Appendix~\ref{app-sec:details}. We define the corresponding phase frequency as 
\begin{equation}
    \omega_{\phi}^{f0g1}\equiv\frac{d}{dt}\arg(\alpha^{f0g1}(t)),
\end{equation}
which determines the emitted photon frequency, $\omega_{\text{ph}}^{f0g1}$ through Eq.~\eqref{eq:freq-relation-eff}. In Fig.~\ref{fig:cali-results}(d), we show the measured phase frequency $ \omega_{\phi}^{f0g1}$ under different $\ket{f0}$--$\ket{g1}$ drive conditions. At relatively weak drive amplitudes, $\omega_{\phi}^{f0g1}$ exhibits only a weak dependence on the drive frequency for a fixed drive amplitude, indicating an approximately linear relation between the drive frequency and the emitted-photon frequency. As the drive strength increases, a pronounced frequency dependence of $\omega_{\phi}^{f0g1}$ emerges, leading to the nonlinear mapping observed in the strong-driving regime. As we show below, this nonlinear behavior also originates from the external drive, which modifies the relationship between the applied drive frequency and the emitted photon frequency.

\begin{figure*}
    \centering
    \includegraphics{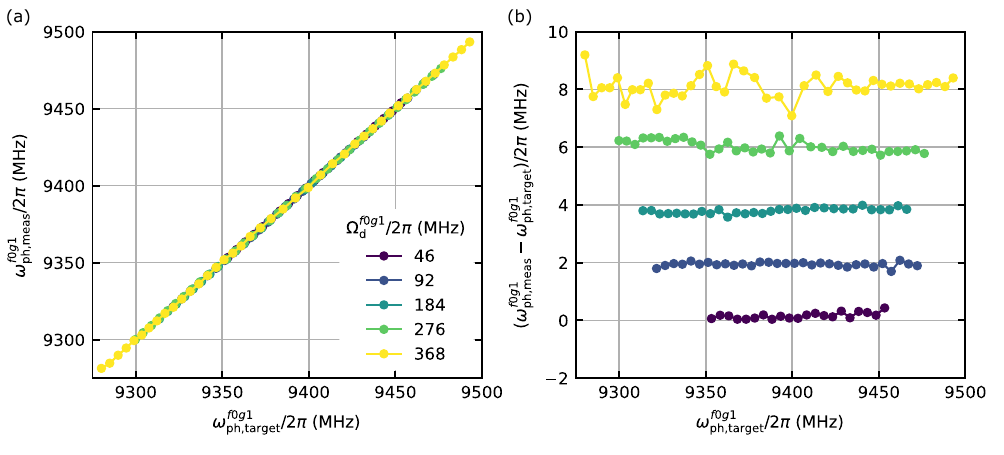}
    \caption{(a)~Comparison between the photon frequency obtained from blind calibration, $\omega_{\text{ph,target}}^{f0g1}$ and that measured directly from the emitted photon, $\omega_{\text{ph,meas}}^{f0g1}$. Different colors indicate different drive power $\Omega_{\text{d}}^{f0g1}$ for the $\ket{f0}$--$\ket{g1}$ transition. (b)~Difference between $\omega_{\text{ph,target}}^{f0g1}$ and $\omega_{\text{ph,meas}}^{f0g1}$. The datasets for different drive amplitudes are offset vertically by $2$~MHz for clarity, as indicated by the grids. The colors in (a) are used consistently in (b).}
    \label{fig:photon-freq-results}
\end{figure*}

In general, the effective coupling between $\ket{E}$ and $\ket{I}$ can be controlled by the applied drive. For the present implementation using $\ket{f0}$--$\ket{g1}$ Raman transition, the detuning $\delta^{f0g1}$ of the applied drive from the $\ket{f0}$--$\ket{g1}$ transition consequently gives rise to the following time dependence of the effective coupling strength
\begin{equation}
    g^{f0g1}(t)=\left|g_{\text{eff}}^{f0g1}\right|\exp(-i\delta^{f0g1} t),
    \label{eq:g-eff-t}
\end{equation}
where $\delta^{f0g1}=\omega^{f0g1}_{\mathrm{d}}-\left(\omega_{gf}-\omega_{\mathrm{r}}\right)$. $\omega_{\mathrm{r}}$ is the resonator frequency for photon emission. It is also the frequency of the intermediate state $\ket{I}$ for the rotating frame we used in the derivation of Eq.~\eqref{eq:freq-relation-eff}. The magnitude of the effective coupling, $g_{\text{eff}}^{f0g1}$, is proportional to the external drive strength $\Omega_{\mathrm{d}}^{f0g1}$~\cite{pechal2014microwave,pechal2016microwave}, 
\begin{equation}
    g_{\text{eff}}^{f0g1}\propto\Omega_{\mathrm{d}}^{f0g1},
    \label{eq:eff-coupling-strength}
\end{equation}
even for the hybridized resonator--filter system we use~\cite{miyamura2026deterministic}.
Upon substituting Eq.~\eqref{eq:g-eff-t} into Eq.~\eqref{eq:freq-relation-eff} and accounting for the corresponding rotating-frame frequency $\omega_{\mathrm{r}}$, we obtain the target photon frequency in the experiment
\begin{equation}
\begin{split}
    \omega_{\text{ph,target}}^{f0g1}&\equiv \omega_{\mathrm{ph,rot}}+\omega_{\mathrm{r}}\\
    &=\omega_{gf}-\omega_{\text{d}}^{f0g1}+\omega_{\phi}^{f0g1}.\label{eq:freq-relation-f0g1}
\end{split}    
\end{equation}

In Fig.~\ref{fig:photon-freq-results}(a), we plot the frequency $\omega_{\text{ph,meas}}^{f0g1}$ from the direct measurement on the emitted photon versus the frequency $\omega_{\text{ph,target}}^{f0g1}$ obtained from Eq.~\eqref{eq:freq-relation-f0g1}. These photons were generated under the same drive condition $\{\Omega_{\text{d}}^{f0g1},\omega_{\text{d}}^{f0g1}\}$ as used in Figs.~\ref{fig:cali-results}(c) and (d), and the frequency $\omega_{\text{ph,meas}}^{f0g1}$ is obtained by performing the Fourier transform on the emitted-photon waveform~\cite{sunada2026efficient,miyamura2025generation}. The two frequencies derived from different methods match well for all the drive conditions. For clarity, we show their difference in Fig.~\ref{fig:photon-freq-results}(b). Both figures show that the two methods agree quantitatively over the entire parameter range.

In Eq.~\eqref{eq:freq-relation-f0g1}, $\omega_{gf}$ denotes the bare qubit transition frequency measured in the absence of the Raman drive. Therefore, the experimentally extracted $\omega_{\phi}^{f0g1}$ naturally incorporates the drive-induced frequency shifts. These shifts produce both amplitude-dependent frequency offsets and a nonlinear dependence of the photon frequency on the drive frequency. The ac Stark shift contributes to both effects because it depends on not only the drive amplitude but also the drive frequency. In addition, the Raman drive modifies the effective qubit–resonator coupling and hence the associated Lamb shift. As the drive amplitude increases, the effective coupling becomes stronger, leading to a more pronounced Lamb shift and further enhanced nonlinear dependence on the drive frequency. This calibration provides the complete mapping from experimentally controlled drive parameters to the emitted photon properties required for blind photon shaping.

\subsection{Generation of shaped photons}
After establishing the map between $\{\Omega_{\text{d}}^{f0g1},\omega_{\text{d}}^{f0g1}\}$ and $\{\Gamma^{f0g1},\omega_{\mathrm{ph}}^{f0g1}\}$, we generate photons with desired temporal envelopes and frequencies~\cite{miyamura2025generation}. For a target temporal mode $f_{\text{target}}(t)$, the required time-dependent decay rate $\Gamma_{\mathrm{target}}^{f0g1}(t)$ is calculated using Eq.~\eqref{eq:decay-rate}. Given a target photon frequency $\omega_{\text{ph,target}}$, the instantaneous drive amplitude and drive frequency, $\{\Omega^{f0g1}_{\text{d,target}}(t),\omega^{f0g1}_{\text{d,target}}(t)\}$, are determined from the experimentally calibrated mapping. Thus, the external drive pulse is given as
\begin{equation}
\begin{split}
    \tilde{\Omega}_{\text{d}}^{f0g1}(t)&=\Omega^{f0g1}_{\text{d,target}}(t)\\&\times\exp\left(i\int_0^t\omega^{f0g1}_{\text{d,target}}(\tau)d\tau+i\arg\left(f_{\text{target}}(t)\right)\right).
\end{split}
\label{eq:drive-pulse}
\end{equation}
According to Eqs.~\eqref{eq:g-eff-t} and~\eqref{eq:eff-coupling-strength}, the amplitude modulation part of Eq.~\eqref{eq:drive-pulse} determines the strength of the coupling $g^{f0g1}(t)$, and the frequency modulation determines the phase of the coupling. The final phase term imposes the phase profile of the target temporal mode.

In the experiment, we generate photons with mutually orthogonal temporal modes $\xi_m(t)$ up to $m=2$ as
\begin{equation}
\begin{split}
    \xi_0(t)=&{\sqrt{\frac{\gamma}{2}}}\times\text{sech}\!\left(\gamma\left(t-\frac{T}{2}\right)\right),\\
    \xi_1(t)=&\frac{\sqrt{6\gamma}}{\pi}\,\gamma \left(t-\frac{T}{2}\right)\times\text{sech}\!\left(\gamma\left(t-\frac{T}{2}\right)\right),\\
    \xi_2(t)=&\frac{\sqrt{10\gamma}}{8\pi^2}\left[12\gamma^2 \left(t-\frac{T}{2}\right)^2-\pi^2\right]\\
    &\times\text{sech}\!\left(\gamma\left(t-\frac{T}{2}\right)\right).
    \label{eq:temporal modes}
\end{split}
\end{equation}
Here $\gamma$ is the pulse-bandwidth parameter, and $T$ is the total temporal-mode length. These modes are mutually orthogonal and can be used as a basis for temporal-mode-based quantum information processing and multiplexed quantum communication. The accurate generation of such orthogonal temporal modes is therefore an important benchmark for itinerant-photon control and quantum-state-transfer applications~\cite{penas2024multiplexed,sunada2026temporal,hernandez2026emission}. In the experiment, we choose a temporal-mode length of $T=2$~$\mu$s and $\gamma/2\pi=1.25$~MHz. These parameters do not sacrifice the completeness of the photon waveform while remaining short enough compared to the qubit's energy-relaxation and dephasing times. 

In addition to temporal-mode shaping, we generate photons with identical envelopes but at different carrier frequencies, $\omega_{\text{ph,target}}$. See Appendix~\ref{app:whole_wf_results} for the results. Frequency-selective photon generation provides access to frequency-bin encoding and multiplexed quantum networking, where multiple communication channels can coexist within the same transmission line~\cite{o2025deterministic,wang2026generation,yang2025deterministic}. 

To quantify the quality of the generated shaped photon, we introduce two metrics
\begin{align}
    F_{\mathrm{amp}}&=\left(\frac{\int|f_{\mathrm{target}}(t)||f_{\mathrm{meas}}(t)|dt}{\sqrt{\int|f_{\mathrm{target}}(t)|^2dt\int|f_{\mathrm{meas}}(t)|^2dt}}\right)^2,\label{eq:mode-fidelity}\\
    F_{\mathrm{mode}}&=\left|\frac{\int f^*_{\mathrm{target}}(t)f_{\mathrm{meas}}(t)dt}{\sqrt{\int|f_{\mathrm{target}}(t)|^2dt\int|f_{\mathrm{meas}}(t)|^2dt}}\right|^2.\label{eq:full-fidelity}
\end{align}
Here, $F_{\mathrm{amp}}$ quantifies the agreement between the target and measured amplitude envelopes, irrespective of their phases, whereas $F_{\mathrm{mode}}$ quantifies their overall temporal-mode overlap, accounting for both amplitude and phase differences.

\begin{figure}
\centering
    \includegraphics{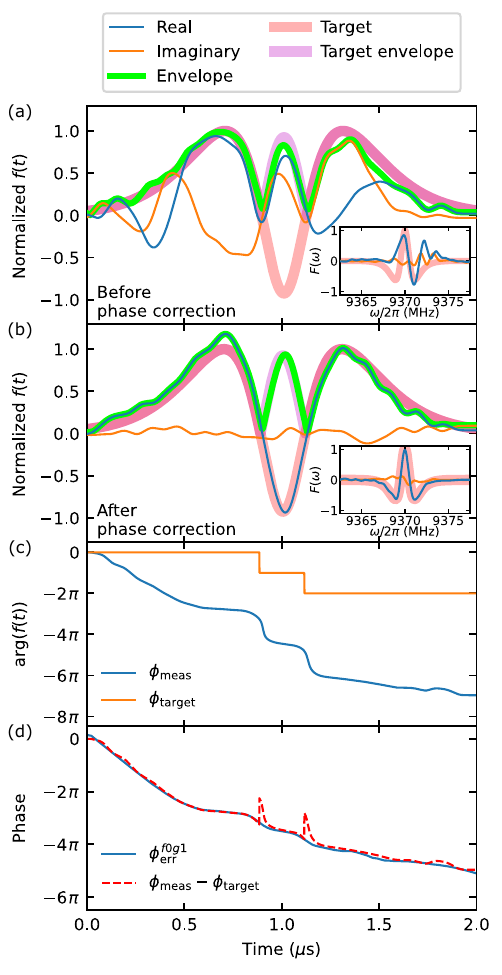}
    \caption{Measured waveforms for photon shaping with the mode function $\xi_2(t)$, and the carrier frequency at $\omega_{\mathrm{ph,target}}/2\pi=9370$ MHz. (a), (b)~Measured photon shape before and after the phase correction, respectively. The waveforms shown here are already demodulated at the target frequency, $\omega_{\text{ph,target}}/2\pi=9370$~MHz. The blue and orange curves are the real and imaginary parts of the demodulated waveform, respectively. The light-green thick curve is the envelope of the demodulated waveform. The transparent red and magenta curves are the target waveform $f_\mathrm{target}(t)$ and its envelope, respectively. The inset in each panel shows the corresponding normalized complex spectrum $F(\omega)=\mathcal{F}[f(t)]$. The blue and orange curves are the real and imaginary parts of the measured complex spectrum, while the transparent red curve shows the target spectrum $F_{\mathrm{target}}(\omega)=\mathcal{F}[f_{\mathrm{target}}(t)]$. (c)~Measured phase~(blue curve)~of the generated photon before phase correction, $\phi_{\text{meas}}$. The orange curve is the phase of the target waveform $f_\mathrm{target}(t)$, $\phi_{\text{target}}$. (d)~Accumulated phase distortion~(dark blue solid curve)~from the Ramsey experiment, $\phi_{\text{err}}^{f0g1}$. The red dashed curve is the difference between the phases of $f_\mathrm{target}(t)$ and $f_\mathrm{meas}(t)$.}
    \label{fig:shaping_results}
\end{figure}

Table~\ref{tab:shaping-f0g1} summarizes these metrics of the generated photons. The high values of $F_{\mathrm{amp}}$ indicate that the temporal amplitude envelopes are well reproduced, whereas the lower values of $F_{\mathrm{mode}}$ reveal residual phase distortions. As a representative example, in Fig.~\ref{fig:shaping_results} we show the result of photon shaping with the target mode function $\xi_2(t)$ and at the carrier frequency $\omega_{\mathrm{ph,target}}/2\pi=9370$ MHz. Additional results for other temporal modes and photon frequencies are presented in Appendix~\ref{app:whole_wf_results}. As shown in Fig.~\ref{fig:shaping_results}(a), there is an obvious phase distortion in the generated photon waveform. As discussed in Ref.~\citenum{yang2023deterministic}~and~\citenum{miyamura2025generation}, such distortion originates from imperfect control of the instantaneous photon frequency. The inset in Fig.~\ref{fig:shaping_results}(a) shows the corresponding complex spectrum $F_{\mathrm{meas}}(\omega)$, obtained by Fourier transforming the measured waveform. Its real and imaginary parts deviate substantially from the target spectrum, reflecting the residual frequency-dependent phase error. Although they can be characterized and corrected through direct photon measurements, here we demonstrate that the same correction can be achieved using our blind-shaping protocol, with measurements performed solely on the superconducting emitter qubit.

From Eq.~\eqref{eq:freq-relation-eff}, the frequency of the emitted photon can be extracted from the effective coupling's detuning and the phase frequency. For the $\ket{f0}$--$\ket{g1}$ Raman implementation, Eq.~\eqref{eq:freq-relation-f0g1} gives the instantaneous photon frequency error relative to the target frequency as
\begin{equation}
    \delta_{\text{ph}}^{f0g1}(t)=\omega_{gf}-\omega_{\text{d,target}}^{f0g1}(t)+\omega_{\phi}^{f0g1}(t)-\omega_{\text{ph,target}},\label{eq:detuning-relation-f0g1}
\end{equation}
where $\omega_{\text{d,target}}^{f0g1}(t)$ is the instantaneous drive frequency specified by the generation pulse. Since the qubit transition frequency and the applied drive waveform are known, the only quantity that needs to be experimentally determined is the phase frequency $\omega_{\phi}^{f0g1}(t)$.

We extract $\omega_{\phi}^{f0g1}(t)$ using a Ramsey measurement based on the pulse sequence in Fig.~\ref{fig:cali-results}(b), replacing the constant calibration pulse with the time-dependent photon generation pulse. By progressively extending the duration of the generation pulse from $t=0$ to $t=T$ and delaying the final $\pi/2$ pulse accordingly, we reconstruct the phase $\arg\left(\alpha(t)\right)$ at successive times. Differentiating this phase with respect to time yields $\omega_{\phi}^{f0g1}(t)$. Substituting the measured $\omega_{\phi}^{f0g1}(t)$ into Eqs.~\eqref{eq:detuning-relation-f0g1} yields the instantaneous detuning $\delta_{\text{ph}}^{f0g1}(t)$ of the generated photon from its target frequency. The corresponding accumulated phase distortion is given by the time integral of this detuning,
\begin{equation}
\phi_{\mathrm{err}}^{f0g1}(t)=\int_0^t\delta^{f0g1}_{\text{ph}}(\tau)d\tau.
\end{equation}

As shown in Fig.~\ref{fig:shaping_results}(d), the accumulated phase error inferred from the Ramsey measurement agrees well with the phase distortion observed in the generated photon. This agreement demonstrates that our protocol can characterize photon-frequency errors without direct access to the propagating photon. The peaks in the red dashed line arise from the imperfection of the amplitude at the nodes in the generated $\xi_2$ mode, which are not exactly zero. Unlike the ideal case, in which the phase changes abruptly at a node, these residual amplitudes produce a smoother phase transition. This does not prevent our protocol from identifying and correcting the phase distortion. We then compensate for the detuning-induced phase by modifying the phase of the generation pulse according to~\cite{yang2023deterministic,miyamura2025generation}
\begin{equation}
    \tilde{\Omega}_{\text{d,corrected}}^{f0g1}(t) =\tilde{\Omega}_{\text{d}}^{f0g1}(t)\exp\left(i\phi_{\mathrm{err}}^{f0g1}(t)\right).
\end{equation}
As shown in Fig.~\ref{fig:shaping_results}(b), the phase distortion in the generated photon waveform is strongly suppressed. The inset provides a complementary view from the frequency domain. After correction, the measured complex spectrum closely agrees with the target spectrum, demonstrating the precise control of the photon frequency. The corresponding results based on the phase-corrected pulse of other generated photons are also shown in Table~\ref{tab:shaping-f0g1}. After the phase correction, $F_{\mathrm{mode}}$ approaches $F_{\mathrm{amp}}$, indicating that the dominant phase distortion has been effectively removed. Importantly, this correction is achieved solely from measurements performed on the superconducting qubit, without direct measurement of the emitted photon.

\begin{table}[ht!]
    \centering
    \caption{Mode-overlap metrics $F_{\mathrm{amp}}$ and $F_{\mathrm{mode}}$ defined in Eqs.~\eqref{eq:mode-fidelity} and~\eqref{eq:full-fidelity} of photons generated through the $\ket{f0}$--$\ket{g1}$ transition before [superscribed as $(0)$] and after (superscribed as $\text{final}$) the phase correction.}

    \begin{tabular}{cccccc}
        \hline
        Target mode &$\omega_{\mathrm{ph,target}}/2\pi$~(MHz) &$F^{(0)}_{\mathrm{amp}}$&$F_{\mathrm{mode}}^{(0)}$&
        $F^{\text{final}}_{\mathrm{amp}}$&$F_{\mathrm{mode}}^{\text{final}}$\\
        \hline
        \hline
        $\xi_0(t)$&$9370$ & 0.987 &0.818 & 0.991 & 0.988\\
        $\xi_0(t)$&$9400$ & 0.995 &0.932 & 0.990 & 0.980\\
        $\xi_0(t)$&$9430$ & 0.994 &0.849 & 0.993 & 0.986\\
        \hline
        $\xi_1(t)$&$9370$ & 0.991 &0.107 & 0.987 & 0.974\\
        $\xi_1(t)$&$9400$ & 0.988 &0.679 & 0.989 & 0.972\\
        $\xi_1(t)$&$9430$ & 0.989 &0.694 & 0.988 & 0.971\\
        \hline
        $\xi_2(t)$&$9370$ & 0.973 &0.156 & 0.976 & 0.967\\
        $\xi_2(t)$&$9400$ & 0.977 &0.381 & 0.984 & 0.971\\
        $\xi_2(t)$&$9430$ & 0.986 &0.506 & 0.982 & 0.973\\
        \hline
    \end{tabular}
    \label{tab:shaping-f0g1}
\end{table}

\section{Conclusion and discussion}

In this work, we have demonstrated a blind photon shaping protocol for the generation of frequency-tunable shaped microwave photons using measurements performed solely on a superconducting qubit. Based on this protocol, we generated photons over a carrier frequency range of $60$~MHz, while independently controlling temporal modes with a bandwidth parameter of $\gamma/2\pi=1.25$~MHz. These results demonstrate that our method provides a hardware-efficient strategy for microwave photon shaping and offers a practical route toward scalable modular superconducting quantum networks~\cite{kurpiers2018deterministic,kurpiers2019quantum,campagne2018deterministic}.

It is noteworthy that the experimental interface consists of a resonator coherently coupled to a Purcell filter. As discussed in Ref.~\citenum{miyamura2026deterministic}, this coupled system supports two hybridized emission modes. Although the theoretical model introduced in Sec.~\ref{sec:theory} describes a qubit coupled to a single interface mode, our protocol remains valid in the present setting. Under our experimental conditions, the internal dynamics of the resonator–filter system are fast compared with the timescale of the controlled photon emission. The resonator and filter amplitudes therefore adiabatically follow the emitter evolution. Consequently, the phase relation between $f(t)$, $g(t)$, and $\alpha(t)$ used in Sec.~\ref{sec:theory} remains valid to a good approximation. Further details are provided in Appendix~\ref{app-sec:Q-R-F system}.

The complex probability amplitude measurement of the qubit, $\alpha(t)$, can be extended beyond photon shaping to characterize and optimize quantum communication. By applying the Ramsey protocol to both the sender and receiver nodes, the complex amplitudes of the two qubits can be monitored throughout the communication process. Comparing these amplitudes provides information about the time-reversal symmetry of the transfer process, as well as possible amplitude and phase distortions introduced by the communication channel. This information can then be used to optimize the waveform control and improve the communication performance. Details are provided in Appendix~\ref{app-sec:ramsey-for-communication}.

Looking ahead, integrating the blind-shaping photon generation protocol into multi-node quantum networks could enable automated, node-local recalibration across multiple temporal and frequency channels without dedicated field-monitoring hardware. The combination of programmable temporal-mode control~\cite{sunada2026temporal,hernandez2026emission}, frequency tunability~\cite{o2025deterministic,miyamura2026deterministic,wang2026generation}, and emitter-only characterization therefore provides a promising approach for developing more flexible microwave quantum interfaces and for scaling communication protocols to larger modular superconducting quantum systems.

\begin{acknowledgments}
We thank S. Tamate, P.A. Spring, J. Ilves and S. Inoue for fruitful discussions.
This work was supported in part by the University of Tokyo Forefront Physics and Mathematics Program to Drive Transformation (FoPM), a World-leading Innovative Graduate Study (WINGS) Program, the Ministry of Education, Culture, Sports, Science and Technology (MEXT) Quantum Leap Flagship Program (Q-LEAP) (Grant No.\ JPMXS0118068682), the JSPS Grant-in-Aid for Scientific Research (KAKENHI) (Grant Nos.\ JP22H04937 and JP26KJ0797), the JST CREST (Grant No.\ JPMJCR23I4), and the Japan Science and Technology Agency (JST) Adopting Sustainable Partnerships for Innovative Research Ecosystem (ASPIRE)~(Grant Number JPMJAP2513).

\end{acknowledgments}

\FloatBarrier
\nocite{*}

\appendix
\section{Experimental Setup\label{app_sec:setup}}
The setup of our experiment is shown in Fig.~\ref{app_fig:setup}. 
In the experiment, a Keysight Quantum Control System~(QCS) is used to generate the qubit control pulses, Raman-drive pulses, readout pulses, and the Josephson parametric amplifier (JPA) pump pulse. The QCS is also used for the down-conversion and digitization of the measured signals. Owing to its wide output frequency range (DC to $16$~GHz) and 2-GHz real-time bandwidth, the QCS can directly synthesize all microwave control pulses used in the experiment without additional in-phase/quadrature~(I/Q) mixers, except for the JPA pump. Since the JPA pump frequency is approximately twice the signal frequency (around $18$~GHz in our setup), a frequency doubler is inserted in the JPA pump line to generate the required pump signal~\cite{kono2026high}. To keep the phase of the single-photon signal coherent over multiple measurements, the intrinsic local oscillator frequencies of these drive channels need to satisfy the following equations~\cite{ilves2020demand}:
\begin{figure}[t]
    \centering
    \includegraphics{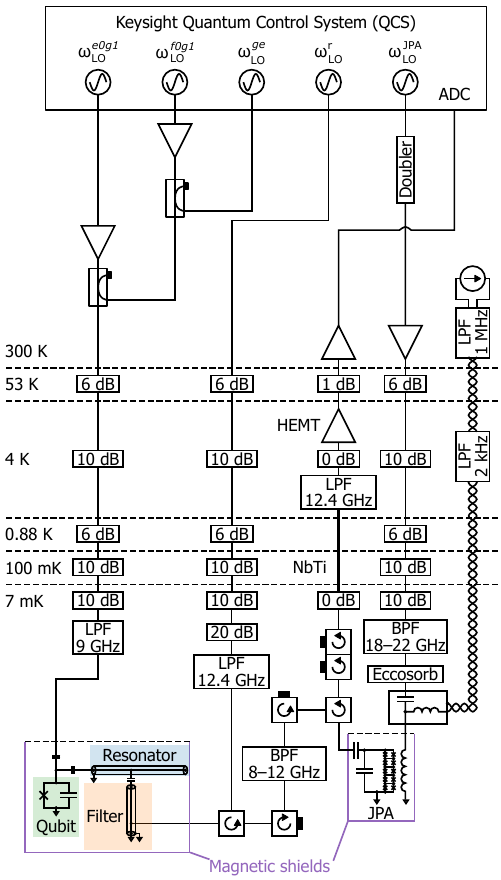}    
    \caption{Measurement setup used in the experiment. LPF, low-pass filter; HEMT, high-electron-mobility transistor; BPF, band-pass filter; ADC, analog-to-digital converter; and JPA, Josephson parametric amplifier. Five output channels of the Keysight Quantum Control System (QCS) are used to generate the control pulses for the $\ket{e0}$--$\ket{g1}$ drive, $\omega^{e0g1}_{\mathrm{LO}}$, $\ket{f0}$--$\ket{g1}$ drive, $\omega^{f0g1}_{\mathrm{LO}}$, the qubit drive, $\omega^{ge}_{\mathrm{LO}}$, the readout drive, $\omega^{r}_{\mathrm{LO}}$, and the JPA control pulse, $\omega^{\text{JPA}}_{\mathrm{LO}}$.}
    \label{app_fig:setup}
\end{figure}

\begin{equation}
    \begin{split}
        \omega^{f0g1}_{\mathrm{LO}}+\omega^{\mathrm{r}}_{\mathrm{LO}}-2\omega^{ge}_{\mathrm{LO}}&=0,\\
        2\omega^{e0g1}_{\mathrm{LO}}+\omega^{ge}_{\mathrm{LO}}-\omega^{\mathrm{r}}_{\mathrm{LO}}&=0,
    \end{split}
\end{equation}

The energy-relaxation and dephasing times of the qubit are listed in Table~\ref{tab:sys_parameter}. The relaxation times between the higher levels are extracted using the method described in Ref.~\citenum{pechal2016microwave}, where additional pulse sequences are used to cancel the effect of relaxation out of the relevant subspace. For the Ramsey dephasing times, the relaxation out of the two-level subspace was also considered in the fitting. The bare parameters for the resonator and the filter are also listed.

 \begin{table}[t]
    \caption{System parameters.}
    \centering
    \begin{ruledtabular}
    \begin{tabular}{lcr}
    Qubit $\ket{g}$--$\ket{e}$ frequency & $\omega_{ge}/2\pi$ (MHz) & 7981\\
    Qubit $\ket{e}$--$\ket{f}$ frequency & $\omega_{ef}/2\pi$ (MHz) & 7625\\
    \hline
    $\ket{g}$--$\ket{e}$ energy-relaxation time & $T_1^{ge}$ ($ \mathrm{\mu s}$) & $20\pm4$ \\
    $\ket{g}$--$\ket{e}$ Ramsey dephasing time & $T_2^{ge}$ ($ \mathrm{\mu s}$) &$21\pm6$\\
    $\ket{g}$--$\ket{e}$ echo dephasing time & $T_{2e}^{ge}$ ($ \mathrm{\mu s}$) &$23\pm4$\\
    $\ket{e}$--$\ket{f}$ energy-relaxation time & $T_1^{ef}$ ($ \mathrm{\mu s}$) &$10\pm 2$\\
    $\ket{e}$--$\ket{f}$ Ramsey dephasing time & $T_2^{ef}$ ($ \mathrm{\mu s}$) &$9\pm2$\\
    \hline
    Resonator bare frequency & $\omega_\mathrm{r}/2\pi$ (MHz) & 9380\\
    Filter frequency & $\omega_\mathrm{f}/2\pi$ (MHz) & 9390\\
    Filter external coupling &$\kappa_\mathrm{f}/2\pi$ (MHz)&100\\
    Resonator--filter coupling strength &$J/2\pi$ (MHz) &44\\
    Resonator--qubit coupling strength &$g_{\mathrm{qr}}/2\pi$ (MHz)  &140\\
    \end{tabular}
    \end{ruledtabular}
    \label{tab:sys_parameter}
\end{table}

\section{Details of Ramsey measurements\label{app-sec:details}}
As we mentioned in Sec.~\ref{sub-sec:2-2-chara}, the measurement outcomes from the Ramsey-type sequence allow us to extract the phase of the complex probability amplitude $\alpha(t)$. We will explain it in this section. 

Using Eq.~\eqref{eq:single-ex-wf} as a reference, we write the wavefunction of the system after the Raman drive during the Ramsey-type sequence as
\begin{equation}
    \ket{\Psi}_{\text{R}}=\frac{1}{\sqrt{2}}\ket{G}+\frac{1}{\sqrt{2}}\left[\alpha(t)\ket{E}+\beta(t)\ket{I}+\ket{G}\otimes\ket{\psi(t)}\right].
\end{equation}
Recalling the scheme shown in Fig.~\ref{fig:scheme}(a), $\{\ket{G},\ket{I},\ket{E}\}$ can be represented as $\{\ket{G}=\ket{G,0},\ket{I}=\ket{G,1},\ket{E}=\ket{E,0}\}$. The first $\ket{G}$~($\ket{E}$) represents the ground~(excited) state in the qubit emitter, and the second $\ket{0}$~($\ket{1}$) represents the no~(one) excitation in the resonator. 
Thus, the following $\pi/2$ rotation along $X$- or $Y$-axis changes the state into
\begin{align}
\begin{split}
    \ket{\Psi}_X&=\frac{1}{2}\left[1-\alpha(t)\right]\ket{G,0}+\frac{1}{2}\left[1+\alpha(t)\right]\ket{E,0}\\
    &+\frac{1}{2}\beta(t)\left(\ket{G,1}+\ket{E,1}\right)\\
    &+\frac{1}{2}\left(\ket{G,0}\otimes\ket{\psi}+\ket{E,0}\otimes\ket{\psi}\right),
\end{split}\\
\begin{split}
    \ket{\Psi}_Y&=\frac{1}{2}\left[1+i\alpha(t)\right]\ket{G,0}+\frac{i}{2}\left[1-i\alpha(t)\right]\ket{E,0}\\
    &+\frac{1}{2}\beta(t)\left(\ket{G,1}+i\ket{E,1}\right)\\
    &+\frac{1}{2}\left(\ket{G,0}\otimes\ket{\psi}+i\ket{E,0}\otimes\ket{\psi}\right).
\end{split}    
\end{align}
In both cases, the emitter is subsequently measured in the $\{\ket{G},\ket{E}\}$ basis. Equivalently, these two sequences implement measurements of the pre-pulse emitter state in the $(\{\ket{+},\ket{-}\}$ and $\{\ket{+i},\ket{-i}\}$ bases, respectively. The resulting probabilities are
\begin{equation}
    \begin{split}
        P(\ket{+})&=\frac{1}{2}\left[1-\Re(\alpha(t))\right],\\
        P(\ket{-})&=\frac{1}{2}\left[1+\Re(\alpha(t))\right],\\
        P(\ket{+i})&=\frac{1}{2}\left[1-\Im(\alpha(t))\right],\\
        P(\ket{-i})&=\frac{1}{2}\left[1+\Im(\alpha(t))\right].
    \end{split}
\end{equation}
Here we have used the normalization condition, $\left|\alpha(t)\right|^2+\left|\beta(t)\right|^2+\braket{\psi|\psi}=1$. Since the resonator and the output field have been traced out, only the coherence on the emitter remains. Thus, $\alpha(t)$ is calculated as 
\begin{equation}
    \alpha(t)=P(\ket{-})-P(\ket{+})+i\left[P(\ket{-i})-P(\ket{+i})\right],
\end{equation}
from which we obtain its phase and the corresponding phase frequency $\omega_{\phi}$.

\section{Stark-shift calibration\label{app:stark_shift}}
Due to the hardware settings of the QCS, the amplitudes of the external Raman drives used in the experiment are specified by the normalized output voltage of the corresponding QCS channels, $V_{\mathrm{d}}$, rather than by their physical drive strengths. To establish a physical calibration of the drive amplitudes, we characterize the ac Stark shift induced by the Raman drives.

\begin{figure*}
    \centering
    \includegraphics{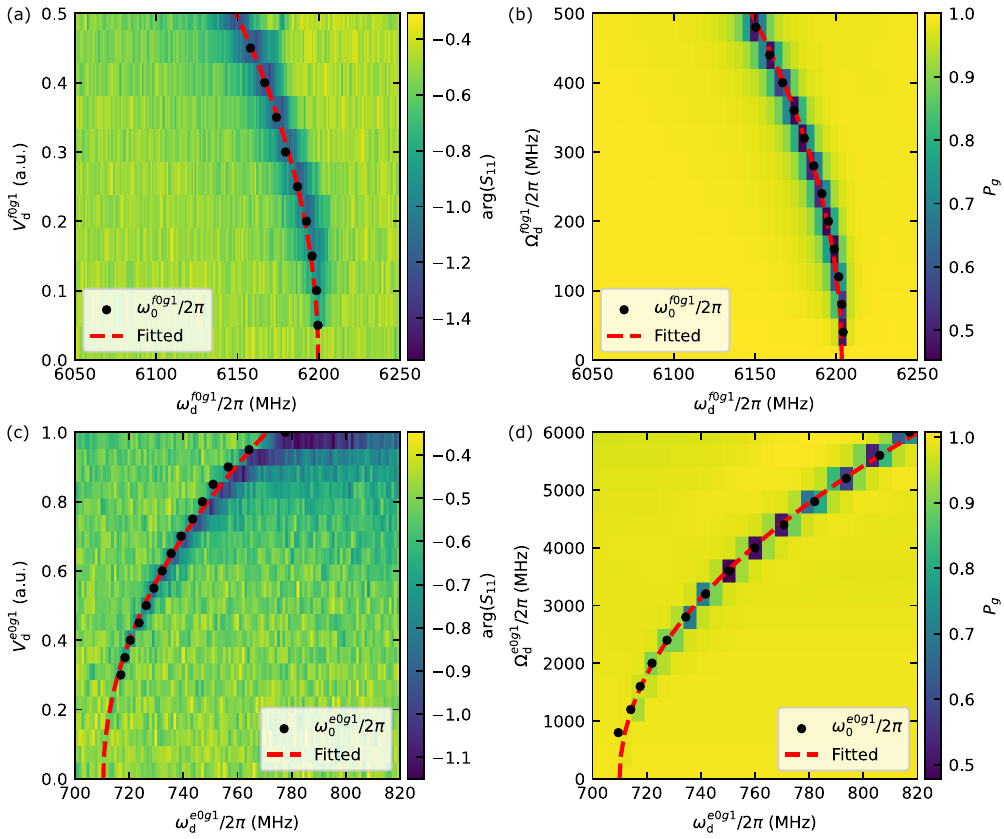}
    \caption{Calibration of ac Stark shifts in two Raman processes.~(a)~Experimental data and (b)~numerical simulation for the $\ket{f0}$--$\ket{g1}$ transition. (c)~Experimental data and (d)~numerical simulation for the $\ket{e0}$--$\ket{g1}$ transition. The black dots show the Stark-shifted resonance frequencies extracted by fitting the resonance curves to Lorentzian lineshapes, while the red dashed curves show quadratic fits of the resulting Stark shifts. Color scales in (a) and (c) represent the phase $\arg(S_{11})$ of the readout signal in the experiment. $P_g$ in (b) and (d) is the qubit $\ket{g}$ state population in the numerical simulation.}
    \label{app_fig:stark_single}
\end{figure*}

The Stark shift measurement is performed by simultaneously applying an external Raman drive and a weak probe pulse to the readout resonator, while the qubit is initialized in $\ket{g}$. When the Raman drive is sufficiently detuned from the corresponding Raman transition, the qubit remains in $\ket{g}$. As the drive frequency approaches the Raman resonance, the small photon population generated in the resonator by the probe pulse can be transferred to the qubit excited state $\ket{f}$~($\ket{e}$) through the $\ket{g1}$--$\ket{f0}$~($\ket{g1}$--$\ket{e0}$) Raman process, resulting in a different probe signal response. The experimental results are shown in Figs.~\ref{app_fig:stark_single}(a) and (c), respectively. 

At each drive amplitude, we fit the measured response with a Lorentzian function and extract the Stark-shifted resonance frequency. The fitted result provides the relation between the Stark shift and the Raman-drive amplitude expressed in QCS output units. 

Independently, using the system parameters in Table~\ref{tab:sys_parameter}, we numerically calculate the Stark shift as a function of the drive strength $\Omega_{\text{d}}$. The simulated results are shown in Figs.~\ref{app_fig:stark_single}(b) and~(d). Both the experimental and simulated Stark shifts are fitted with quadratic functions,
\begin{equation}
\Delta\omega_{\mathrm{Stark}}=C_{\mathrm{exp}}V_\mathrm{d}^2,
\qquad
\Delta\omega_{\mathrm{Stark}}=C_{\mathrm{sim}}\Omega_\mathrm{d}^2.
\end{equation} 
Since the same Stark shift is obtained in the experiment and simulation, the conversion between the QCS output amplitude and the physical drive strength is given by
\begin{equation}
\Omega_\mathrm{d}=\sqrt{\frac{C_{\mathrm{exp}}}{C_{\mathrm{sim}}}}~V_\mathrm{d}.
\end{equation}
This procedure yields
\begin{equation}
    \begin{split}
        \Omega_{\text{d}}^{f0g1}/2\pi&=552\times V_{\text{d}}^{f0g1}~\text{MHz},\\
        \Omega_{\text{d}}^{e0g1}/2\pi&=4492\times V_{\text{d}}^{e0g1}~\text{MHz},\\
    \end{split}
\end{equation}
where $V_{\mathrm{d}}$ denotes the normalized QCS output amplitude.

The large difference between the conversion factors of the two Raman drives originates from the setup shown in Fig.~\ref{app_fig:setup}. The $\ket{f0}$--$\ket{g1}$ drive line was coupled to the $\ket{e0}$--$\ket{g1}$ drive line via a directional coupler with $6$-dB attenuation. In addition, the amplifier used on the $\ket{e0}$--$\ket{g1}$ drive line provides approximately $13$-dB more gain than the amplifier used on the $\ket{f0}$--$\ket{g1}$ drive line, together resulting in a total power difference of $19$~dB.

\section{Results of $\ket{e0}$--$\ket{g1}$ Raman transitions\label{app:e0_g1_results}}
\begin{figure*}
    \centering
    \includegraphics{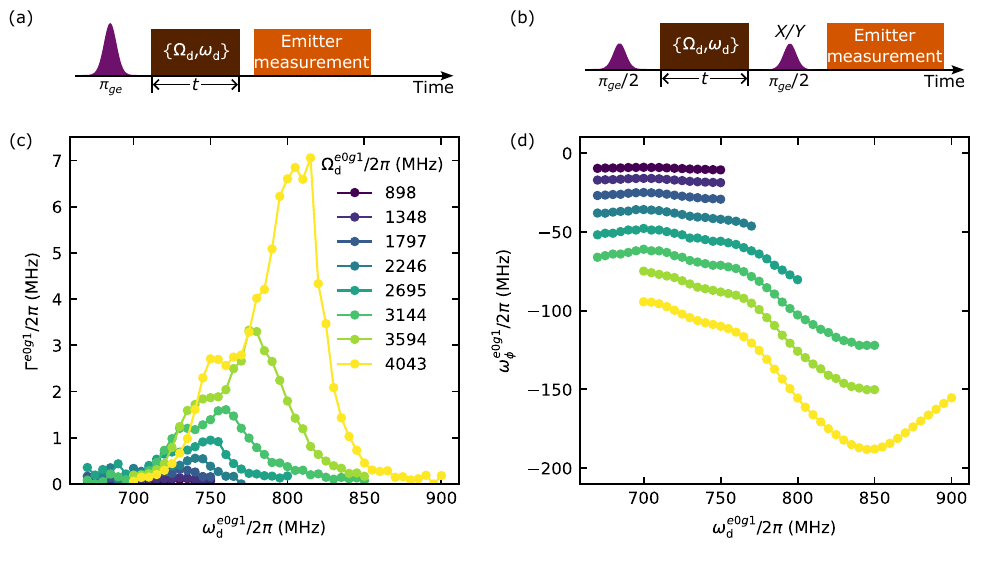}

    \caption{Decay and Ramsey measurement using the $\ket{e0}$--$\ket{g1}$ transition.
    (a)~Pulse sequence for extracting the emitter decay rate, $\Gamma^{e0g1}$. For the $\ket{e0}$--$\ket{g1}$ transition, the $\ket{E}$ state is prepared by a $\pi_{ge}$ pulse. The population decay rate of the $|E\rangle$ state is measured as a function of the drive condition $\{\Omega_{\text{d}}^{e0g1},\omega_{\text{d}}^{e0g1}\}$. (b)~Ramsey-type sequence for extracting the phase evolution of the complex probability amplitude $\alpha(t)$ under the Raman drive. The first $\pi/2$ rotation between $\ket{G}$ and $\ket{E}$ is implemented by a $\pi_{ge}/2$ pulse for the $\ket{e0}$--$\ket{g1}$ transition, and the second one is a $\pi_{ge}/2$ pulse again.
    (c)~Measured decay rate $\Gamma^{e0g1}$ under different $\ket{e0}$--$\ket{g1}$ drive conditions.
    (d)~Measured phase frequency $\omega_{\phi}^{e0g1}$ under different $\ket{e0}$--$\ket{g1}$ drive conditions. The colors in (c), corresponding to different drive powers, are used consistently in (d).}
    \label{fig:cali-results-e0g1}
\end{figure*}

As mentioned in the main text, we also demonstrate our protocol with the $\ket{e0}$--$\ket{g1}$ transition. We first calibrate the mapping between $\{\Omega_{\text{d}}^{e0g1},\omega_{\text{d}}^{e0g1}\}$ and $\{\Gamma^{e0g1},\omega_{\mathrm{ph}}^{e0g1}\}$. The results are shown in Fig.~\ref{fig:cali-results-e0g1}. The drive strength is calibrated based on a Stark-shift experiment. As in the $\ket{f0}$--$\ket{g1}$ case, Eq.~\ref{eq:freq-relation-eff} gives the photon frequency relative to the rotating-frame reference used to describe the effective Raman interaction. Transforming this result back to the laboratory frame gives the emitted-photon frequency as
\begin{equation}
\omega_{\text{ph,target}}^{e0g1}=\omega_{ge}+2\omega_{\text{d}}^{e0g1}+\omega_{\phi}^{e0g1}.
    \label{eq:freq-relation-e0g1}
\end{equation}
Here $\omega_{ge}$ denotes the bare qubit transition frequency measured in the absence of the Raman drive.

\begin{figure*}
    \centering
    \includegraphics{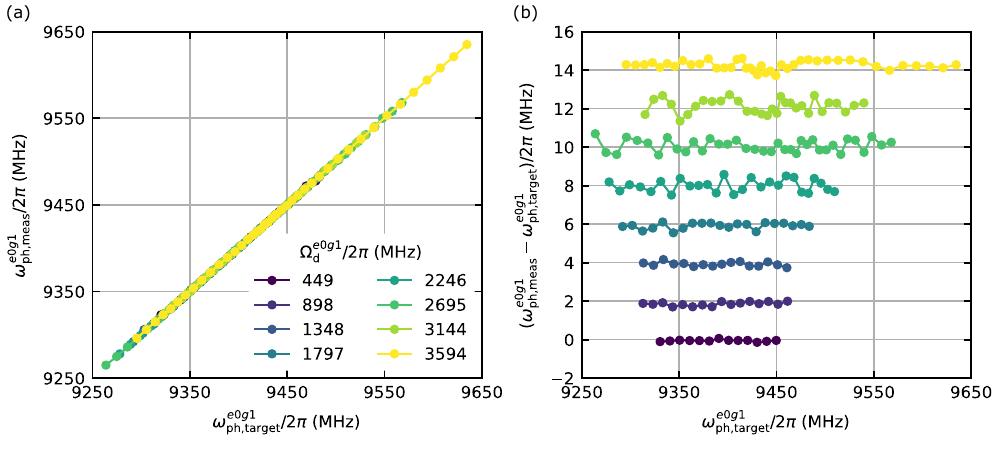}
    \caption{(a)~Comparison between the photon frequency obtained from blind calibration, $\omega_{\text{ph,target}}^{e0g1}$ and that measured directly from the emitted photon, $\omega_{\text{ph,meas}}^{e0g1}$. Different colors indicate different drive power $\Omega_{\text{d}}^{e0g1}$ for the $\ket{e0}$--$\ket{g1}$ transition. (b)~Difference between $\omega_{\text{ph,target}}^{e0g1}$ and $\omega_{\text{ph,meas}}^{e0g1}$. The datasets for different drive amplitudes are offset vertically by $2$~MHz for clarity, as indicated by the grids. The colors in (a) are used consistently in (b).}
    \label{fig:photon-freq-results-e0g1}
\end{figure*}

In Fig.~\ref{fig:photon-freq-results-e0g1}(a), we show the frequency obtained from Eq.~\eqref{eq:freq-relation-e0g1} compared with the frequency from the direct measurement on the emitted photon, and Fig.~\ref{fig:photon-freq-results-e0g1}(b) shows their difference. Both figures show that the two methods agree quantitatively over the entire parameter range. Thus, the external drive pulse to shape a photon based on the $\ket{e0}$--$\ket{g1}$ transition is given as
\begin{equation}
\begin{split}
    \tilde{\Omega}_{\text{d}}^{e0g1}(t)&=\Omega^{e0g1}_{\text{d,target}}(t)\\
    &\times\exp\left(i\int_0^t\omega^{e0g1}_{\text{d,target}}(\tau)d\tau+\frac{i}{2}\arg\left(f_{\text{target}}(t)\right)\right).
\end{split}
\end{equation}

We also conduct the photon shaping based on the $\ket{e0}$--$\ket{g1}$ transition. Generated photon waveforms can be found in Appendix~\ref{app:whole_wf_results}. We also apply the same pulse design and phase correction processes. The obtained metrics of the photon shapes are shown in Table~\ref{tab:shaping-e0g1}. The only difference is that the phase compensation relation now reads
\begin{align}
    &\delta_{\text{ph}}^{e0g1}(t)=\omega_{ge}+2\omega_{\text{d}}^{e0g1}(t)+\omega_{\phi}^{e0g1}(t)-\omega_{\text{ph,target}},\label{eq:detuning-relation-e0g1}\\
    &\phi_{\mathrm{err}}^{e0g1}(t)=\int_0^t\delta^{e0g1}_{\text{ph}}(\tau)d\tau,\\
    &\tilde{\Omega}_{\text{d,corrected}}^{e0g1}(t) = \tilde{\Omega}_{\text{d}}^{e0g1}(t)\exp(-i\phi_{\mathrm{err}}^{e0g1}(t)/2).
\end{align}
The different signs and the factor of $1/2$ arise from the different frequency dependence of the effective Raman coupling for the two transitions, $\ket{f0}$--$\ket{g1}$ and $\ket{e0}$--$\ket{g1}$. 
\begin{table}[ht!]
    \centering
    \caption{Mode-overlap metrics defined in Eqs.~\eqref{eq:mode-fidelity} and~\eqref{eq:full-fidelity} of photons generated through the $\ket{e0}$--$\ket{g1}$ transition before [superscribed as $(0)$] and after (superscribed as $\text{final}$) the phase correction.}

    \begin{tabular}{cccccc}
        \hline
        Target mode &$\omega_{\mathrm{ph,target}}/2\pi$~(MHz) &$F^{(0)}_{\mathrm{amp}}$&$F_{\mathrm{mode}}^{(0)}$&
        $F^{\text{final}}_{\mathrm{amp}}$&$F_{\mathrm{mode}}^{\text{final}}$\\
        \hline
        \hline
        $\xi_0(t)$&$9370$ & 0.982 &0.909 & 0.984 & 0.977\\
        $\xi_0(t)$&$9400$ & 0.986 &0.804 & 0.987 & 0.980\\
        $\xi_0(t)$&$9430$ & 0.973 &0.486 & 0.977 & 0.966\\
        \hline
        $\xi_1(t)$&$9370$ & 0.973 &0.638 & 0.974 & 0.958\\
        $\xi_1(t)$&$9400$ & 0.986 &0.572 & 0.984 & 0.963\\
        $\xi_1(t)$&$9430$ & 0.966 &0.222 & 0.966 & 0.957\\
        \hline
        $\xi_2(t)$&$9370$ & 0.972 &0.094 & 0.974 & 0.960\\
        $\xi_2(t)$&$9400$ & 0.978 &0.004 & 0.979 & 0.965\\
        $\xi_2(t)$&$9430$ & 0.959 &0.002 & 0.959 & 0.944\\
        \hline
    \end{tabular}
    \label{tab:shaping-e0g1}
\end{table}

\section{Validation of the use of resonator--filter systems\label{app-sec:Q-R-F system}}
As discussed in the main text, the experimental device used in this work contains a resonator coupled to a Purcell filter, resulting in a resonator--filter system with two hybridized emission modes. In this section, we show that our protocol remains valid in the presence of the resonator--filter system.

In a rotating frame at the target photon frequency $\omega_{\mathrm{ph,rot}}$, the effective Hamiltonian of the qubit-resonator-filter system can be written as
\begin{equation}
\begin{split}
\hat{H}_{\text{eff}}/\hbar&=\Delta_{\mathrm{r}}\hat{a}^\dagger\hat{a}+\Delta_{\mathrm{f}}\hat{f}^\dagger\hat{f}\\
&+g^*(t)\hat{\sigma}_+\hat{a}+g(t)\hat{\sigma}_-\hat{a}^\dagger+J(\hat{a}^\dagger\hat{f}+\hat{a}\hat{f}^\dagger),    
\end{split}
\label{eq:Hamil-q-r-f-system}
\end{equation}
where $g(t)$ denotes the tunable coupling strength between the emitter qubit and the resonator, and $J$ denotes the coupling strength between the resonator and the Purcell filter. The operators, $\hat{\sigma_{-}}$($\hat{\sigma_{+}}$), $\hat{a}$($\hat{a}^\dagger$), and $\hat{f}$($\hat{f}^\dagger$) annihilate (create) an excitation in the qubit, resonator, and filter, respectively. Here 
\begin{equation}
\Delta_{\mathrm{r}}=\omega_{\mathrm{r}}-\omega_{\mathrm{ph,rot}},
\qquad
\Delta_{\mathrm{f}}=\omega_{\mathrm{f}}-\omega_{\mathrm{ph,rot}}    
\end{equation}
are the corresponding detunings from the target photon frequency. The Purcell filter is coupled to the output transmission line with a decay rate $\kappa$.

Within the single-excitation subspace, the state can be written as
\begin{equation} 
\begin{split}
\ket{\Psi} &= \alpha(t)\ket{1,0,0} + \beta(t)\ket{0,1,0} +\zeta(t)\ket{0,0,1}\\
&+ \ket{0,0,0}\otimes\ket{\psi(t)},
\label{eq:single-ex-wf-filter}     
\end{split}
\end{equation}
where $\alpha(t)$, $\beta(t)$, and $\zeta(t)$ denote the complex probability amplitudes for the emitter qubit, resonator, and Purcell filter, respectively. The state $\ket{\psi(t)}$ describes the propagating photon in the output line, with temporal mode function $f(t)$, as defined in Eq.~\eqref{eq:propa-wf}. The time evolutions of these complex probability amplitudes are
\begin{align}
    \dot{\alpha}(t) &= -ig^*(t)\beta(t),\\ 
    \dot{\beta}(t) &= -ig(t)\alpha(t)-i\Delta_{\mathrm{r}}\beta(t)-iJ\zeta(t),\label{app-eq:beta-time-evo}\\
    \dot{\zeta}(t) &= -iJ\beta(t)-i\Delta_{\mathrm{f}}\zeta(t)-\frac{\kappa}{2}\zeta(t),\label{app-eq:zeta-time-evo}\\
    f(t) &= \sqrt{\kappa}\,\zeta(t).
\end{align} 
To examine the internal dynamics of the resonator-filter subsystem, Eqs.~\ref{app-eq:beta-time-evo} and~\ref{app-eq:zeta-time-evo} can be expressed as 
\begin{equation}
\frac{d}{dt}
\begin{pmatrix}
\beta(t)\\
\zeta(t)
\end{pmatrix}
=-\mathbf{M}
\begin{pmatrix}
\beta(t)\\
\zeta(t)
\end{pmatrix}
-i g(t)\alpha(t)
\begin{pmatrix}
1\\
0
\end{pmatrix},
\label{app-eq:res_filter_evo}    
\end{equation}
where
\begin{equation}
\mathbf{M}=\begin{pmatrix}
i\Delta_{\mathrm{r}} & iJ\\
iJ & \kappa/2+i\Delta_{\mathrm{f}}
\end{pmatrix}.
\label{app-eq:res_filter_evo_matrix}    
\end{equation}
The eigenvalues of $\mathbf{M}$ determine the time scale of the dynamics in the two hybridized resonator-filter modes. When these internal dynamics are faster than the variation of $g(t)\alpha(t)$, the resonator and filter amplitudes adiabatically follow the evolution of the emitter. In this limit, the adiabatic approximation is still valid, giving
\begin{equation}
    \begin{pmatrix}
        \beta(t)\\
        \zeta(t)
    \end{pmatrix} \simeq -i\mathbf M^{-1}
\begin{pmatrix}
1\\
0
\end{pmatrix}
g(t)\alpha(t).
\end{equation}
Therefore, the output temporal mode is approximately 
\begin{equation}
    f(t)\simeq\frac{-\sqrt{\kappa}~J}{J^2+i\Delta_{\mathrm{r}}(\kappa/2+i\Delta_{\mathrm{f}})}~g(t)\alpha(t),
\end{equation}
where the corresponding coefficient for a fixed target photon frequency is time-independent. Consequently,
\begin{equation}
    \frac{d}{dt}\arg \left(f(t)\right)
    \simeq
    \frac{d}{dt}\arg \left(g(t)\right)+\frac{d}{dt}\arg\left(\alpha(t)\right).
\end{equation}
Thus, the relation used for blind photon shaping in Sec.~\ref{sec:theory} is still valid.

A convenient condition for this adiabatic approximation is
\begin{equation}
    \Delta\omega_{\mathrm{ph}},\ |g(t)|\ll
\Lambda_{\mathrm{int}}(\omega_{\mathrm{ph,rot}}),
\label{app-eq:condition}
\end{equation}
where $\Delta\omega_{\mathrm{ph}}$ is the characteristic photon bandwidth and
\begin{equation}
    \Lambda_{\mathrm{int}}(\omega_{\mathrm{ph,rot}})
=
\min_{\lambda\in\operatorname{eig}[\mathbf{M}(\omega_{\mathrm{ph,rot}})]}
|\lambda|
\end{equation}
is the smaller of the two characteristic internal scales in the rotating frame. For each target photon frequency in the lab frame, $\omega_{\mathrm{ph,target}}/2\pi=9370$, $9400$, and $9430~\mathrm{MHz}$, we evaluate the characteristic internal scale directly from the eigenvalues of the matrix $\mathbf M$ in Eq.~\eqref{app-eq:res_filter_evo_matrix}, obtaining
\begin{equation}
    \Lambda_{\mathrm{int}}/2\pi=30.6,\ 35.7,\ \text{and }29.6~\mathrm{MHz},
\end{equation}
respectively. These characteristic scales are larger than the photon-bandwidth parameter, $\gamma/2\pi=1.25$~MHz. The maximum required coupling strength can be estimated from the effective emission rate of an emitter coupled to a resonator–filter system~\cite{miyamura2026deterministic},
\begin{widetext}
\begin{equation}
    \Gamma(\omega_{\mathrm{q}})=\frac{\kappa g^2}{\left(\omega_{\mathrm{q}}-\omega_{\mathrm{r}}-\frac{(\omega-\omega_{\mathrm{f}})J^2}{(\omega_{\mathrm{q}}-\omega_{\mathrm{f}})^2+\kappa^2/4}\right)^2+\frac{\kappa^2}{4}\frac{J^4}{\left((\omega_{\mathrm{q}}-\omega_{\mathrm{f}})^2+\kappa^2/4\right)^2}}\frac{J^2}{(\omega_{\mathrm{q}}-\omega_{\mathrm{f}})^2+\kappa^2/4}.
    \label{app-eq:q-r-f-decay-rate}
\end{equation}
\end{widetext}
In our experiment, the maximum required $\Gamma$ occurs for the temporal mode of $\xi_0$, which is $\Gamma^{\text{max}}=2\gamma=2\pi\times2.5$~MHz. Based on Eq.~\eqref{app-eq:q-r-f-decay-rate} and the system parameters, the corresponding maximum coupling strength between the emitter and the resonator is around $2\pi\times7$~MHz. The maximum coupling strength is therefore smaller than the characteristic internal scales by more than a factor of four. This separation of scales, together with the experimental agreement shown in Figs.~\ref{fig:shaping_results} and Table~\ref{tab:shaping-f0g1}, supports the adiabatic approximation under the conditions used in the experiment.

\section{Complex amplitude measurement for communication experiments\label{app-sec:ramsey-for-communication}}
In this work, we have applied this complex amplitude measurement protocol to a single device. Here, we show that the same protocol can be extended to characterize photon-communication processes involving two spatially separated nodes. 

We consider a communication setup consisting of a sender and a receiver connected via a transmission line. For simplicity, we first consider the case in which both nodes are restricted to the single-excitation manifold and each node consists of a qubit coupled to a resonator. The state of the system is written as
\begin{equation}
    \begin{split}
        \ket{\Psi(t)} &=\alpha_{\mathrm{S}}(t)\ket{E_{\mathrm{S}},0,G_{\mathrm{R}},0} + \beta_S(t)\ket{G_{\mathrm{S}},1,G_{\mathrm{R}},0}\\
        &+\alpha_{\mathrm{R}}(t)\ket{G_{\mathrm{S}},0,E_{\mathrm{R}},0} + \beta_R(t)\ket{G_{\mathrm{S}},0,G_{\mathrm{R}},1}\\
        &+\ket{G_{\mathrm{S}},0,G_{\mathrm{R}},0}\otimes\ket{\psi(t)},
    \end{split}
\end{equation}
where $\alpha_{\mathrm{S(R)}}(t)$ and $\beta_{\mathrm{S(R)}}(t)$ denote the qubit and resonator excitation amplitudes of the sender (receiver), respectively, and $\ket{\psi(t)}$ describes the propagating photon. For simplicity, we use the emitter--resonator model here, but it does not affect the validation of the system with a filter. 

We first apply a $\pi/2$ rotation on the sender side. Then, the time evolution of the system during the communication process is described by the following wave function
\begin{equation}
    \begin{split}
        \ket{\Psi(t)} &=\frac{1}{\sqrt{2}}\bigg(\ket{G_{\mathrm{S}},0,G_{\mathrm{R}},0}\\
        &+\alpha_{\mathrm{S}}(t)\ket{E_{\mathrm{S}},0,G_{\mathrm{R}},0} + \beta_S(t)\ket{G_{\mathrm{S}},1,G_{\mathrm{R}},0}\\
        &+\alpha_{\mathrm{R}}(t)\ket{G_{\mathrm{S}},0,E_{\mathrm{R}},0} + \beta_R(t)\ket{G_{\mathrm{S}},0,G_{\mathrm{R}},1}\\
        &+\ket{G_{\mathrm{S}},0,G_{\mathrm{R}},0}\otimes\ket{\psi(t)}\bigg).
    \end{split}
\end{equation}
If the second $\pi/2$ pulse of the Ramsey experiment is applied on the sender side, again, as in the single node case, only the complex probability amplitude of $\alpha_{\mathrm{S}}(t)$ is preserved. If it is applied on the receiver side, the complex probability amplitude of $\alpha_{\mathrm{R}}(t)$ is preserved. Therefore, by performing the Ramsey measurement independently at the two nodes, we obtain the complex probability amplitude $\alpha_{\mathrm{S}}(t)$ and $\alpha_{\mathrm{R}}(t)$ throughout the communication process.

For an ideal communication process, the dynamics of the receiver side should be a time-reversal of the sender side. Thus, for the complex amplitudes, $\alpha_{\mathrm{S}}(t)$ and $\alpha_{\mathrm{R}}(t)$, their relation is written as
\begin{equation}
    \alpha_{\mathrm{R}}(t)=\exp(i\phi_0)\alpha^*_{\mathrm{S}}(T-t).
    \label{eq-app:commu-complex}
\end{equation}
Here $\phi_0$ is an overall phase due to propagation and the phase conventions of two separated nodes. Consequently, the experimentally measured amplitudes can be compared through the ratio
\begin{equation}
    r(t)=\frac{\alpha_{\mathrm{R}}(t)}{\alpha^*_{\mathrm{S}}(T-t)}.
\end{equation}
For an ideal transfer, $r(t)$ should be time-independent, with $r(t)=e^{i\phi_0}$. Since a constant overall phase does not affect the communication fidelity, we focus on the amplitude and phase variations of $r(t)$.

If $r(t)$ has a time-dependent phase, this indicates a phase distortion in the communication process. This distortion can be fixed by applying the corresponding compensation on the phase of the receiver (sender) coupling $g_{\mathrm{R(S)}}(t)$. If there is a time-dependent amplitude variation, then we need to redesign the coupling strength $g_{\mathrm{R(S)}}(t)$. However, if the amplitude distortion is approximately time-independent and $|r_0|<1$, then this indicates that the communication channel has a loss of $1-|r_0|^2$.

The complex amplitude measurements can further be used to characterize the frequency-dependent response of the communication process. In our protocol, the temporal mode of the emitted photon is determined by the complex amplitude and the complex coupling strength as $f(t)\propto g(t)\alpha(t)$. Therefore, although the experimentally measured quantity is $\alpha(t)$, the corresponding photon waveform can be reconstructed from the measured $\alpha(t)$ and the applied control waveform $g(t)$. In particular, for the sender and receiver, we can define
\begin{equation}
f_{\mathrm{S}}(t)\propto g_{\mathrm{S}}(t)\alpha_{\mathrm{S}}(t),
\qquad
f_{\mathrm{R}}(t)\propto g_{\mathrm{R}}(t)\alpha_{\mathrm{R}}(t),
\label{eq-app:commu-reconstructed-f}
\end{equation}
where the proportionality factors depend on the specific emission and absorption protocols.

For an ideal communication process, the receiver waveform should be the time-reversed complex conjugate of the sender waveform:
\begin{equation}
f_{\mathrm{R}}(t)\propto f_{\mathrm{S}}^*(T-t).
\end{equation}
Thus, from the measured $\alpha_{\mathrm{S}}(t)$ and $\alpha_{\mathrm{R}}(t)$ and the corresponding control waveforms $g_{\mathrm{S}}(t)$ and $g_{\mathrm{R}}(t)$, we can reconstruct the effective input and output temporal modes and characterize their deviation from the ideal time-reversal relation. In the frequency domain, an effective transfer function can then be defined as
\begin{equation}
K_{\mathrm{eff}}(\omega)=\frac{\mathcal{F}\left[f_{\mathrm{R}}^*(T-t)\right]}{\mathcal{F}\left[f_{\mathrm{S}}(t)\right]}.
\label{eq-app:commu-transfer}
\end{equation}
A frequency-independent $K_{\mathrm{eff}}(\omega)$ corresponds to a simple overall amplitude attenuation and phase shift, whereas a frequency-dependent response indicates amplitude and phase distortion of the photon waveform during communication.

Since the experimentally controllable quantity is the emitted photon waveform rather than $\alpha(t)$ directly, the measured effective transfer function can be used to pre-compensate the target photon waveform. For a desired target waveform $f_{\mathrm{target}}(\omega)$, the emitted waveform can be chosen as
\begin{equation}
f_{\mathrm{emit}}(\omega)
=
\frac{f_{\mathrm{target}}(\omega)}
{K_{\mathrm{eff}}(\omega)}.
\label{eq-app:commu-precomp}
\end{equation}
The corresponding control waveform $g_{\mathrm{S}}(t)$ can then be redesigned to generate this pre-compensated photon waveform. In this way, the complex-amplitude measurement provides a means of characterizing the communication-induced distortion and optimizing the experimentally generated photon waveform to improve the communication fidelity.
\section{Generated photon waveforms\label{app:whole_wf_results}}
For the direct measurement of the generated photons, we use the measurement procedure described in Ref.~\citenum{miyamura2025generation}. Briefly, the emitter is prepared in a coherent superposition of the ground and excited states, $\left(\ket{G}\pm\ket{E}\right)/\sqrt{2}$, such that the emitted field contains coherence between the vacuum and single-photon components. After averaging, we take the difference between the two measured waveforms with opposite preparation phases, thereby canceling the background noise while preserving the temporal shape of the signals.

\begin{figure*}
    \centering
    \includegraphics{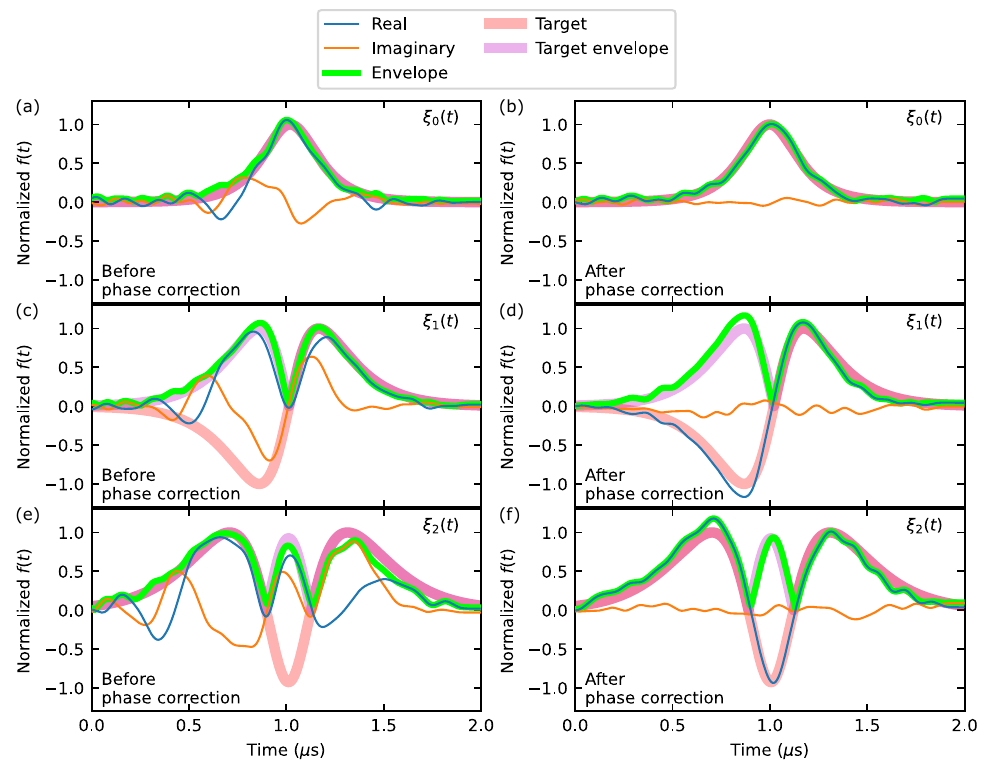}
    \caption{Measured shaped photon waveforms at $\omega_{\mathrm{ph}}/2\pi=9370$ MHz generated through the $\ket{f0}$--$\ket{g1}$ transition. The waveforms shown here are already demodulated at the target frequency, $\omega_{\text{ph,target}}/2\pi=9370$~MHz. The corresponding target mode function is labeled in each subplot.}
    \label{fig:app_wf_f0g1_9370}
\end{figure*}

\begin{figure*}
    \centering
    \includegraphics{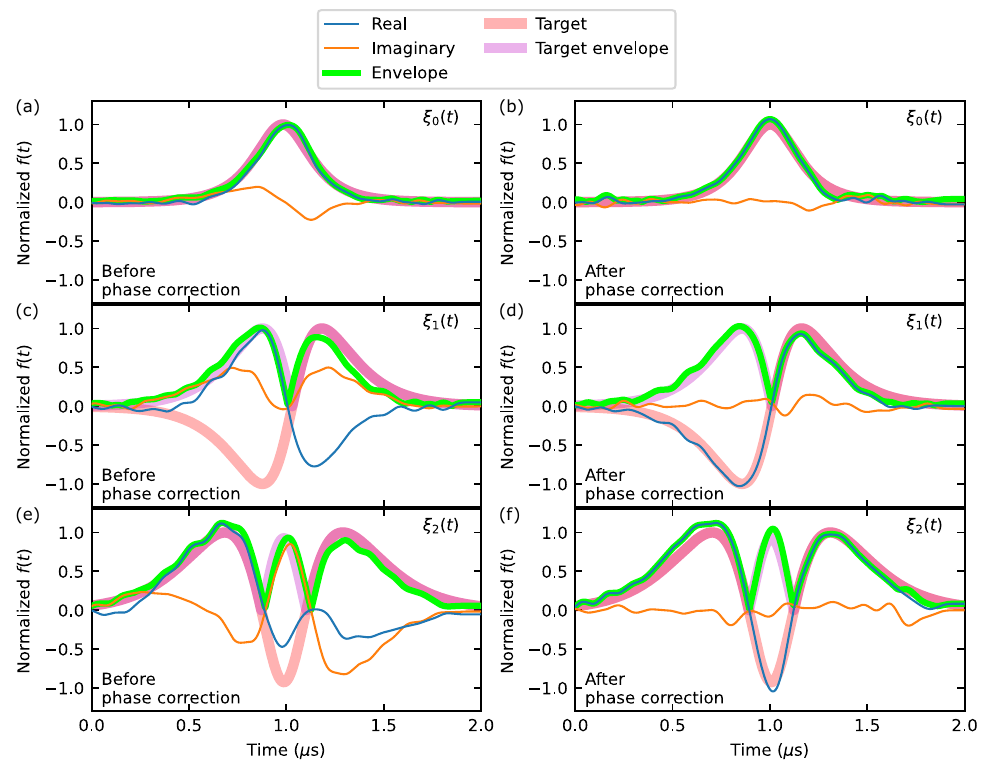}
    \caption{Measured shaped photon waveforms at $\omega_{\mathrm{ph}}/2\pi=9400$ MHz generated through the $\ket{f0}$--$\ket{g1}$ transition. The waveforms shown here are already demodulated at the target frequency, $\omega_{\text{ph,target}}/2\pi=9400$~MHz. The corresponding target mode function is labeled in each subplot.}
    \label{fig:app_wf_f0g1_9400}
\end{figure*}

\begin{figure*}
    \centering
    \includegraphics{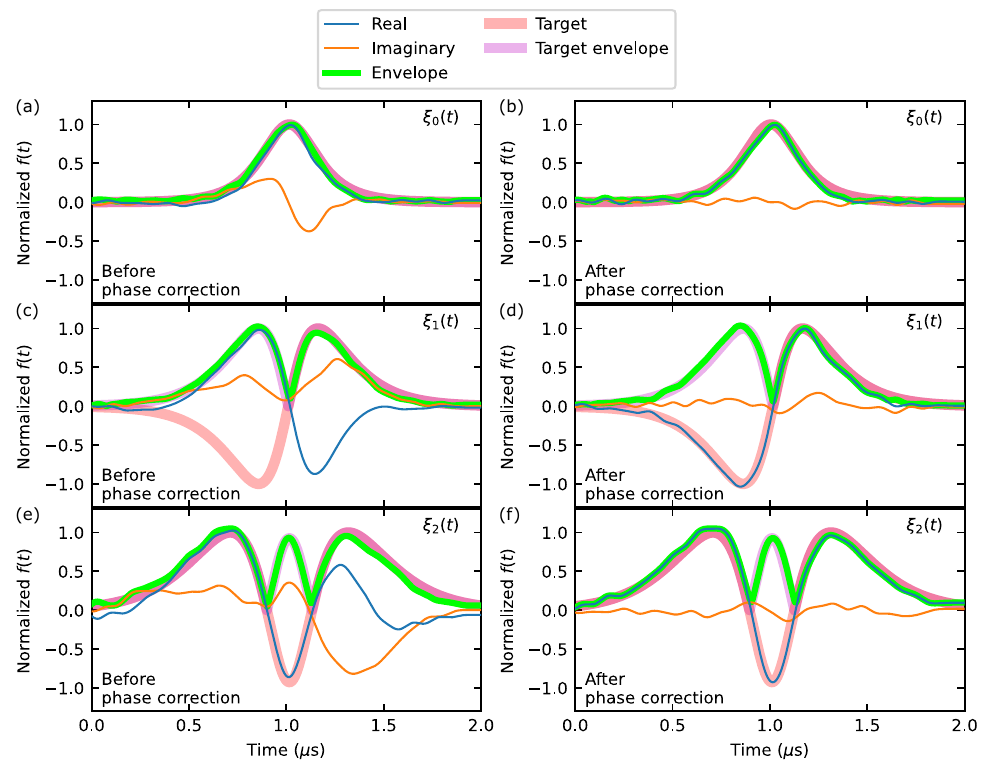}
    \caption{Measured shaped photon waveforms at $\omega_{\mathrm{ph}}/2\pi=9430$ MHz generated through the $\ket{f0}$--$\ket{g1}$ transition. The waveforms shown here are already demodulated at the target frequency, $\omega_{\text{ph,target}}/2\pi=9430$~MHz. The corresponding target mode function is labeled in each subplot.}
    \label{fig:app_wf_f0g1_9430}
\end{figure*}

\begin{figure*}
    \centering
    \includegraphics{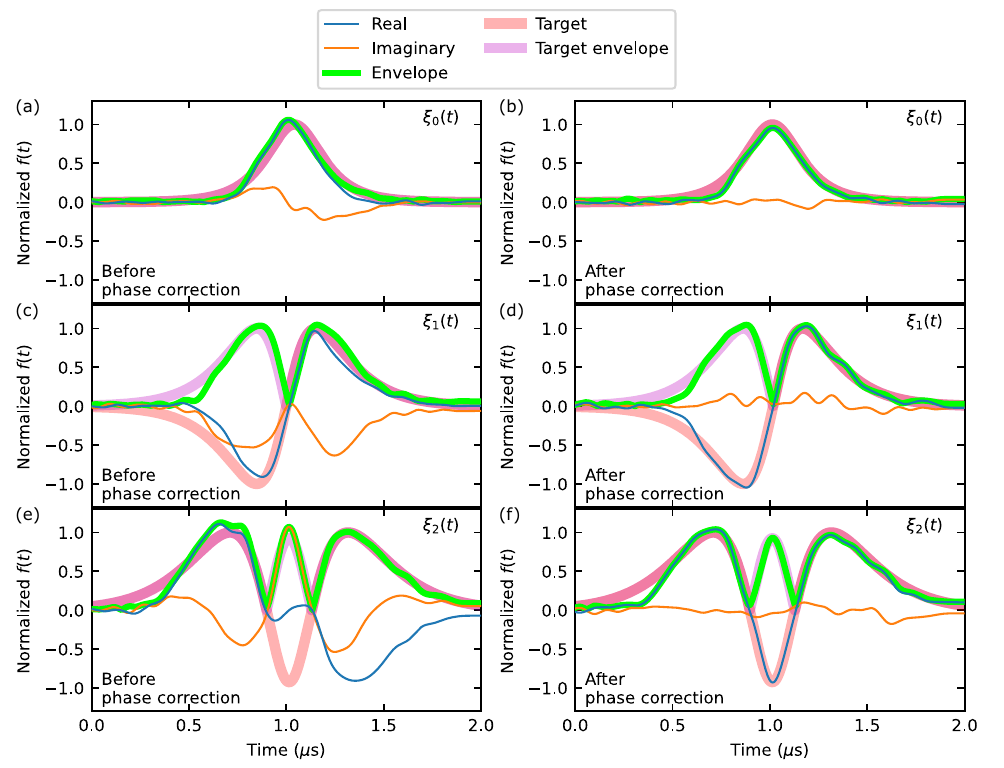}
    \caption{Measured shaped photon waveforms at $\omega_{\mathrm{ph}}/2\pi=9370$ MHz generated through the $\ket{e0}$--$\ket{g1}$ transition. The waveforms shown here are already demodulated at the target frequency, $\omega_{\text{ph,target}}/2\pi=9370$~MHz. The corresponding target mode function is labeled in each subplot.}
    \label{fig:app_wf_e0g1_9370}
\end{figure*}

\begin{figure*}
    \centering
    \includegraphics{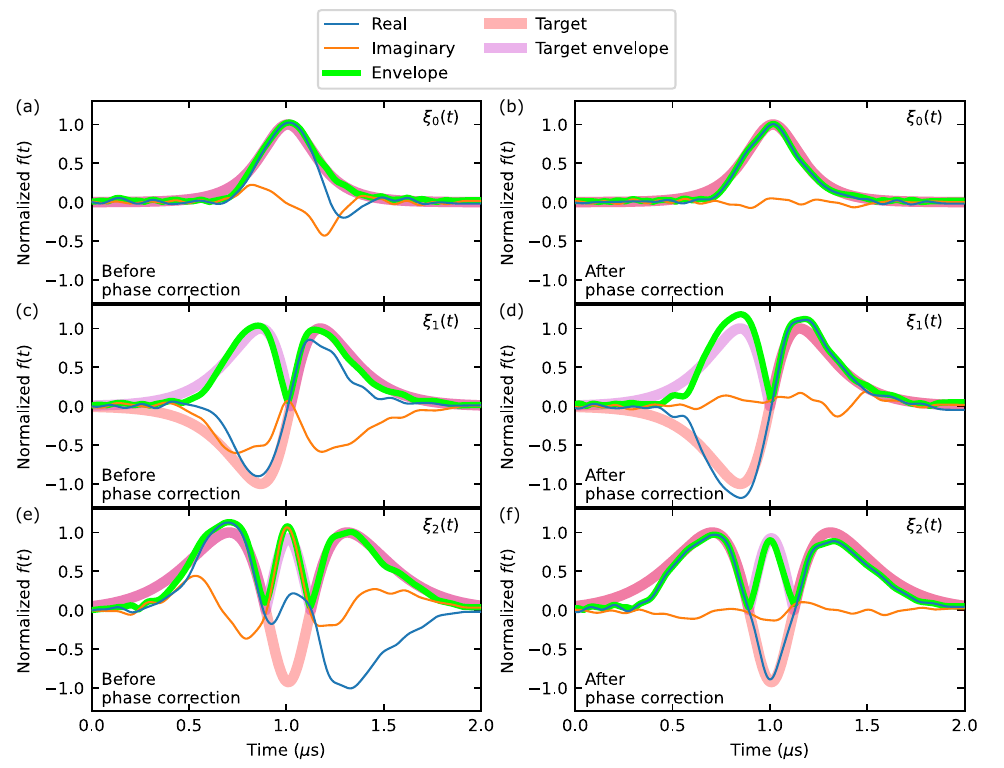}
    \caption{Measured shaped photon waveforms at $\omega_{\mathrm{ph}}/2\pi=9400$ MHz generated through the $\ket{e0}$--$\ket{g1}$ transition. The waveforms shown here are already demodulated at the target frequency, $\omega_{\text{ph,target}}/2\pi=9400$~MHz. The corresponding target mode function is labeled in each subplot.}
    \label{fig:app_wf_e0g1_9400}
\end{figure*}

\begin{figure*}
    \centering
    \includegraphics{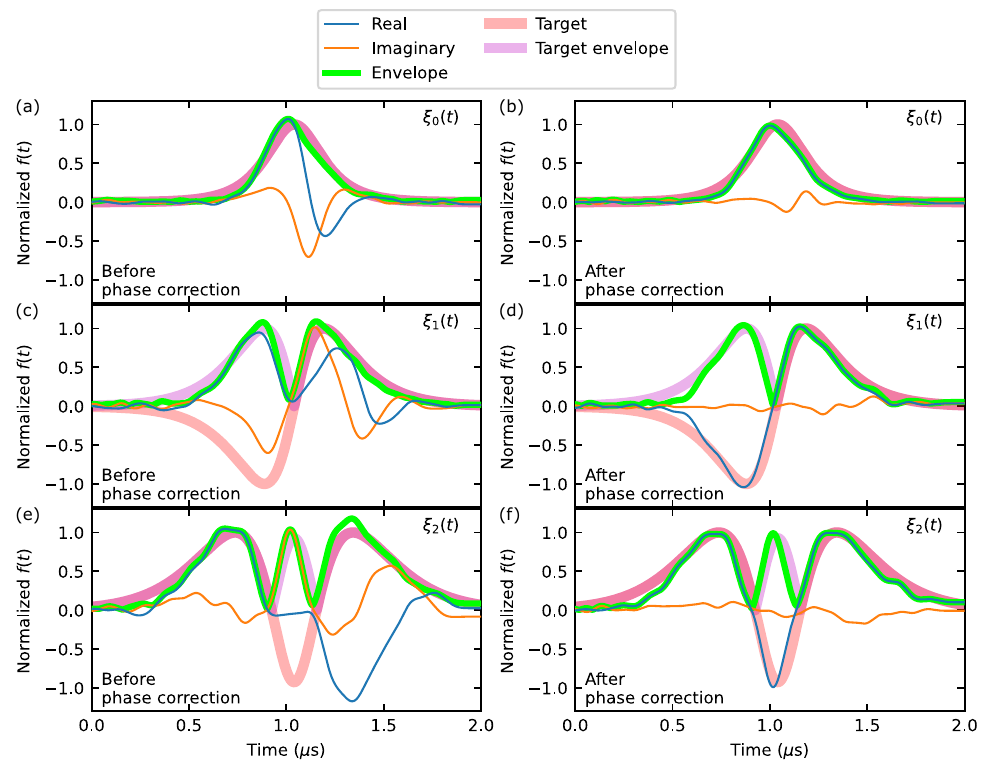}
    \caption{Measured shaped photon waveforms at $\omega_{\mathrm{ph}}/2\pi=9430$ MHz generated through the $\ket{e0}$--$\ket{g1}$ transition. The waveforms shown here are already demodulated at the target frequency, $\omega_{\text{ph,target}}/2\pi=9430$~MHz. The corresponding target mode function is labeled in each subplot.}
    \label{fig:app_wf_e0g1_9430}
\end{figure*}

\begin{figure*}
    \centering
    \includegraphics{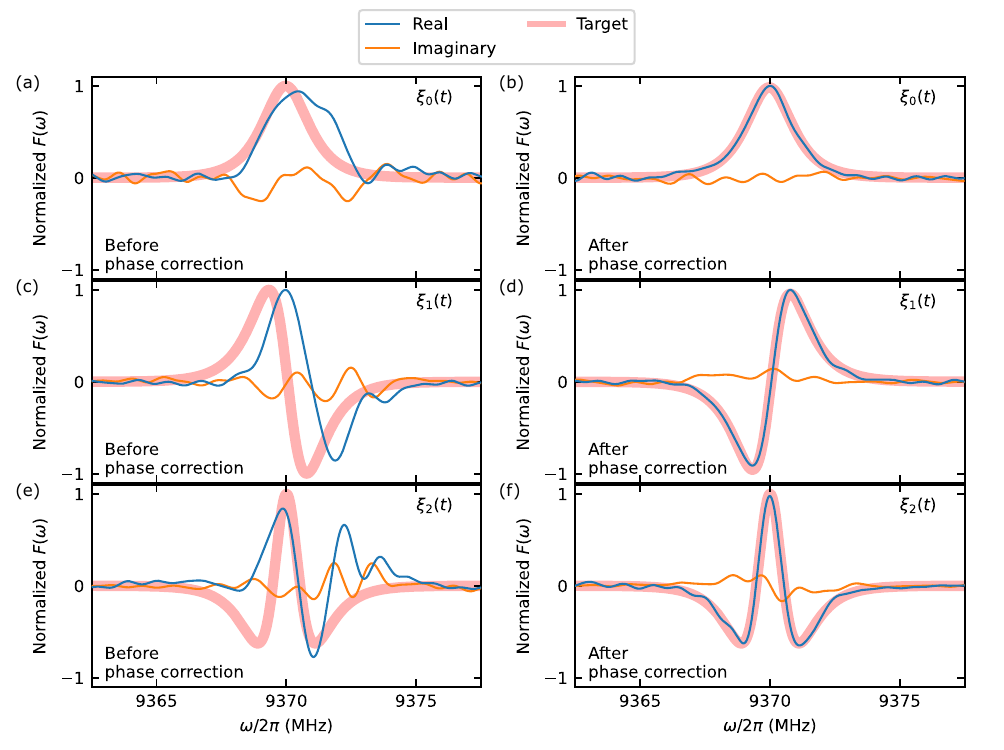}
    \caption{Complex spectra of measured shaped photon waveforms at $\omega_{\mathrm{ph}}/2\pi=9370$ MHz generated through the $\ket{f0}$--$\ket{g1}$ transition. The corresponding target mode function is labeled in each subplot.}
    \label{fig:app_fft_f0g1_9370}
\end{figure*}

\begin{figure*}
    \centering
    \includegraphics{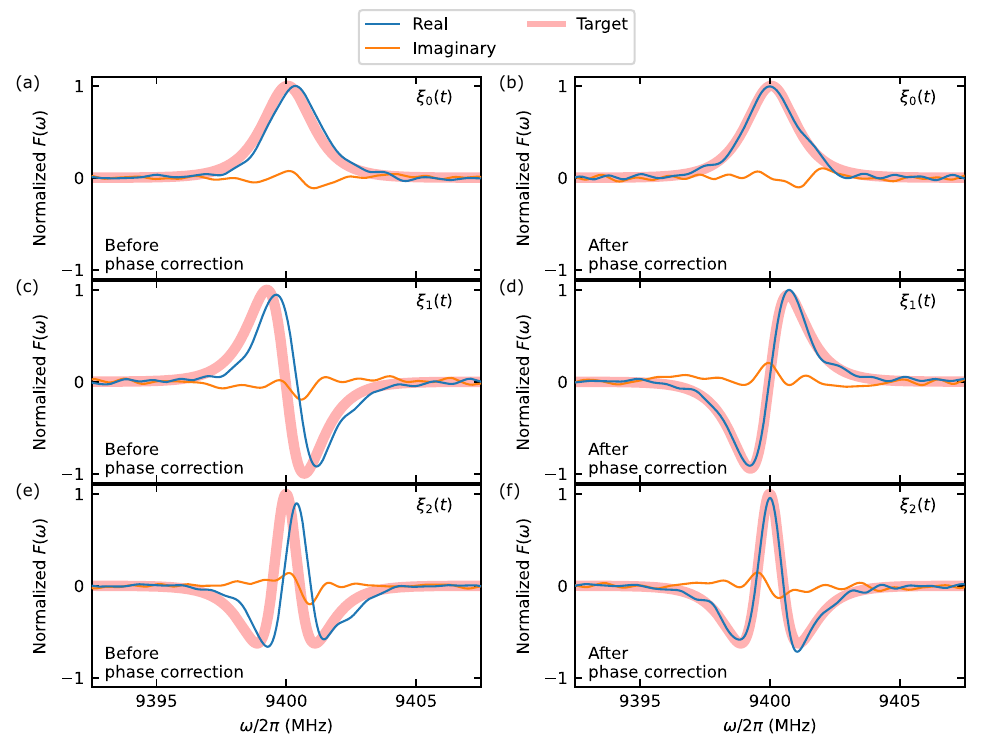}
    \caption{Spectra of measured shaped photon waveforms at $\omega_{\mathrm{ph}}/2\pi=9400$ MHz generated through the $\ket{f0}$--$\ket{g1}$ transition. The corresponding target mode function is labeled in each subplot.}
    \label{fig:app_fft_f0g1_9400}
\end{figure*}

\begin{figure*}
    \centering
    \includegraphics{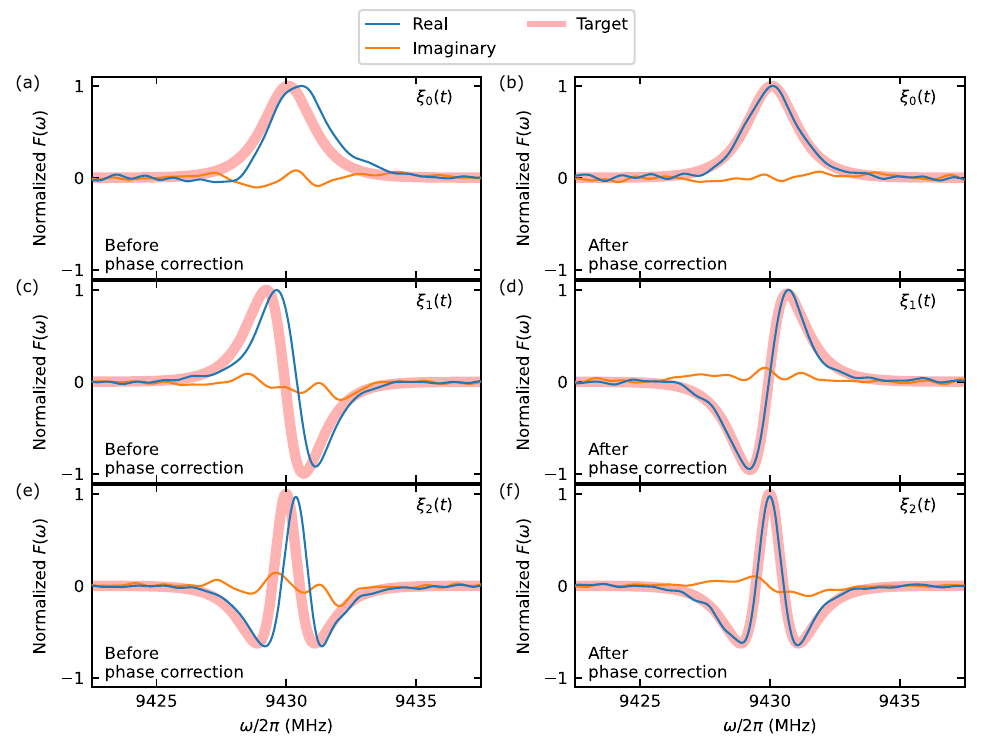}
    \caption{Complex spectra of measured shaped photon waveforms at $\omega_{\mathrm{ph}}/2\pi=9430$ MHz generated through the $\ket{f0}$--$\ket{g1}$ transition. The corresponding target mode function is labeled in each subplot.}
    \label{fig:app_fft_f0g1_9430}
\end{figure*}

\begin{figure*}
    \centering
    \includegraphics{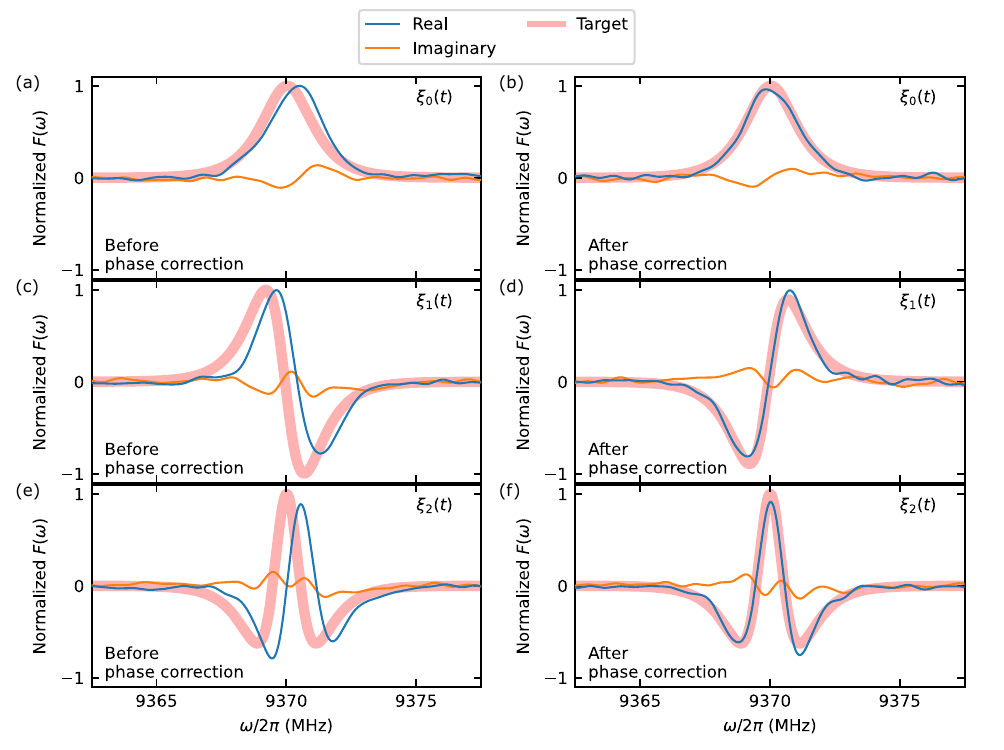}
    \caption{Complex spectra of measured shaped photon waveforms at $\omega_{\mathrm{ph}}/2\pi=9370$ MHz generated through the $\ket{e0}$--$\ket{g1}$ transition. The corresponding target mode function is labeled in each subplot.}
    \label{fig:app_fft_e0g1_9370}
\end{figure*}

\begin{figure*}
    \centering
    \includegraphics{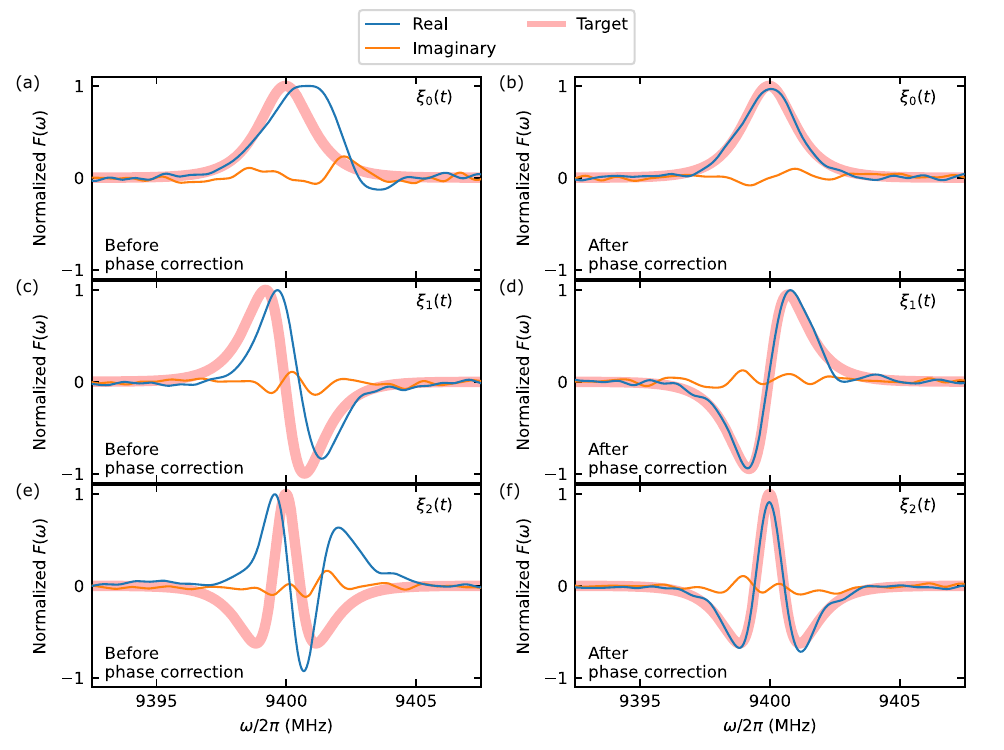}
    \caption{Complex spectra of measured shaped photon waveforms at $\omega_{\mathrm{ph}}/2\pi=9400$ MHz generated through the $\ket{e0}$--$\ket{g1}$ transition. The corresponding target mode function is labeled in each subplot.}
    \label{fig:app_fft_e0g1_9400}
\end{figure*}

\begin{figure*}
    \centering
    \includegraphics{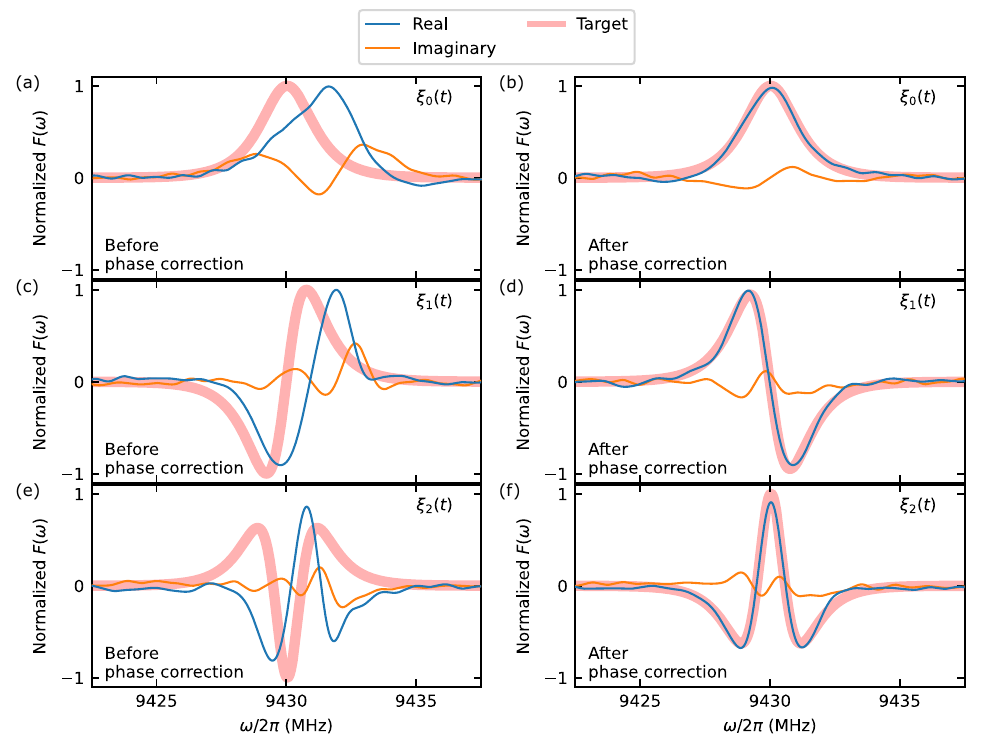}
    \caption{Complex spectra of measured shaped photon waveforms at $\omega_{\mathrm{ph}}/2\pi=9430$ MHz generated through the $\ket{e0}$--$\ket{g1}$ transition. The corresponding target mode function is labeled in each subplot.}
    \label{fig:app_fft_e0g1_9430}
\end{figure*}

Figures~\ref{fig:app_wf_f0g1_9370}--\ref{fig:app_wf_e0g1_9430} show the measured waveforms of the generated photons, while Figs.~\ref{fig:app_fft_f0g1_9370}--\ref{fig:app_fft_e0g1_9430} show the corresponding complex spectra $F(\omega)=\mathcal{F}[f(\omega)]$, both before and after phase correction. The data include shaped photon generated though the $\ket{f0}$--$\ket{g1}$ and $\ket{e0}$--$\ket{g1}$ transitions at different target carrier frequencies, $\omega_\mathrm{ph,target}/2\pi = 9370,~9400,~9430$~MHz.





\clearpage
\bibliography{bibliography}  
\end{document}